\documentclass[11pt,a4paper,aps,prd,superscriptaddress,nofootinbib,preprintnumbers]{revtex4-1}
\usepackage[utf8]{inputenc}
\usepackage{graphicx}
\usepackage{amssymb}
\usepackage{textcomp}
\usepackage{amsmath}
\usepackage{tabularx}
\usepackage{bm}
\usepackage{times}
\usepackage[dvipsnames,table]{xcolor}
\usepackage{hhline}
\usepackage{slashed}
\usepackage{multirow}
\usepackage[table]{xcolor}
\usepackage{array}
\usepackage{verbatim}
\usepackage{cancel}
\usepackage[normalem]{ulem}
\usepackage[sort&compress]{natbib}
\usepackage{gensymb}

\usepackage{array}
\newcolumntype{n}{>{\scriptsize}c}
\usepackage[colorlinks=true, pdfstartview=FitV, linkcolor=blue, citecolor=blue, urlcolor=blue]{hyperref}
\usepackage[capitalise]{cleveref}

\usepackage{makecell}
\usepackage{orcidlink}

\allowdisplaybreaks[4]
\newcommand{\calO}{{\mathcal{O}}}

\newcommand{\C}{ {\tt C} }
\newcommand{\tL}{ {\tt L} }
\newcommand{\tR}{ {\tt R} }

\definecolor{orange}{rgb}{1,0.5,0}

\begin{document}

\title{Probing new physics effects in charmed meson semileptonic decays in SMEFT and $\nu$SMEFT: $c\to d\ell^+ X$ transitions}

\author{Sahabub Jahedi\,\orcidlink{0000-0003-1016-8264}}
\email{sahabub@m.scnu.edu.cn}
\author{Yi Liao\,\orcidlink{0000-0002-1009-5483}}
\email{liaoy@m.scnu.edu.cn}
\author{Xiao-Dong Ma\,\orcidlink{0000-0001-7207-7793}}
\email{maxid@scnu.edu.cn}
\affiliation{State Key Laboratory of Nuclear Physics and Technology, Institute of Quantum Matter, South China Normal University, Guangzhou 510006, China}
\affiliation{South China Center for Theoretical Particle and Nuclear Physics, NSFC and South China Normal University, Guangzhou 510006, China }
\affiliation{Guangdong Basic Research Center of Excellence for Structure and Fundamental Interactions of Matter, Guangdong Provincial Key Laboratory of Nuclear Science, Guangzhou 510006, China}

\preprint{}
\begin{abstract}

We study the charm-to-down-quark semileptonic transitions $c\to d\ell^+X$ $ (\ell=e,\mu)$ as probes of physics beyond the Standard Model (SM), where the neutral lepton $X$ is either an SM left-handed neutrino $\nu$ or a massive right-handed neutrino (RHN) $N$. For both cases, we identify the relevant four-fermion operators within the low-energy effective field theory (LEFT) and its extension with RHNs ($\nu$LEFT), covering both lepton-number/flavor conserving and violating scenarios, and match them onto the corresponding operators of the Standard Model effective field theory (SMEFT) and its extension with RHNs ($\nu$SMEFT). We then analyze the $q^2$ distributions of pseudoscalar ($P$) $\to$ pseudoscalar ($P'$)/vector ($V$) meson decays for different Lorentz structures of the effective operators and assess the impact of the RHN mass. Using the available experimental data for nine $P \to P'/V$ channels relevant to $c\to d$ transitions, we perform a $\chi^2$ analysis to constrain the corresponding ($\nu$)LEFT Wilson coefficients (WCs) in both lepton-flavor-conserving and lepton-flavor-violating scenarios, and subsequently translate these constraints into the ($\nu$)SMEFT WCs through appropriate matching and renormalization group evolution. We further examine the correlations among the WCs in two-dimensional global fits and show how they depend on the charged-lepton and RHN masses, respectively. This analysis provides a unified effective-field-theory framework for investigating light- and heavy-neutrino contributions to semileptonic charm decays.
\end{abstract}

\maketitle

\tableofcontents

\section{Introduction}
\label{sec:intro}

The lack of direct evidence for new physics (NP) beyond the Standard Model (BSM) at the Large Hadron Collider (LHC) has revitalized the search for BSM phenomena in low-energy experiments. In this context, BSM effects may manifest themselves as small deviations from the Standard Model (SM) predictions in high-precision low-energy measurements. In recent years, the BaBar \cite{BaBar:2012obs,BaBar:2013mob}, Belle \cite{Belle:2015qfa,Belle:2016dyj,Belle:2017ilt,Belle:2019rba}, and LHCb \cite{LHCb:2015gmp,LHCb:2017rln,LHCb:2017smo,LHCb:2023uiv,LHCb:2023zxo} collaborations have reported increasingly precise measurements of the lepton flavor universality (LFU) ratios $R(D^{(*)})$, which provide sensitive probes of the flavor-changing charged-current $b\to c\ell\bar{\nu}$ transitions. 
The combined experimental results show a deviation from the corresponding SM predictions at a level of approximately $3\sigma$ obtained by HFLAV \cite{HeavyFlavorAveragingGroupHFLAV:2024ctg}. These deviations naturally raise the question of whether similar effects could manifest themselves in other flavor-changing charged-current processes, particularly in the $c\to d \ell^+ \nu (\ell=e,\mu)$ transitions\footnote{The $c\to s\ell^+\nu$ transitions provide another promising avenue for investigating potential NP effects in the charm-to-strange quark sector, which will be presented in a follow-up study.}. Such processes provide a complementary probe of possible NP effects in the up-type quark sector.

The BESIII Collaboration has performed a number of precision measurements of semileptonic $D$ and $D_s$ decays mediated by $c\to d\ell^+\nu$ transitions, providing increasingly precise experimental inputs for testing the SM and searching for possible deviations. Motivated by these developments, several studies have investigated NP effects in  $c\to d\ell^+\nu$ transitions \cite{Barranco:2013tba,Leng:2020fei,Wang:2022yyn,Mahata:2024kxu,Colangelo:2021dnv}. In particular, ref.~\cite{Leng:2020fei} performed a global analysis of the available meson-to-meson transitions mediated by $c\to d\ell^+\nu$ transitions within the low-energy effective field theory (LEFT) framework \cite{Jenkins:2017jig,Liao:2020zyx}, considering the lepton-flavor-conserving (LFC) scenario. However, at the time of that analysis, several experimentally relevant decay modes had either not yet been measured or measured only less precisely. 

In this work, we revisit the $c\to d\ell^+\nu$ transitions by examining several EFT scenarios with modified neutrino sectors and incorporating updated experimental measurements and newly available observables. We first focus on the SM left-handed neutrino scenario and perform a comprehensive analysis within the LEFT framework, considering both the LFC and lepton-flavor-violating (LFV) interactions. We then translate the resulting LFC and LFV constraints into the Standard Model effective field theory (SMEFT) framework \cite{Buchmuller:1985jz,Grzadkowski:2010es} using the appropriate matching relations. We further consider the possibility that the SM neutrino is a Majorana particle, which can give rise to lepton-number-violating (LNV) interactions. 
Because neutrinos are not directly detected, the invisible particle in the final state could also be a massive state. We therefore extend the analysis to consider a massive right-handed neutrino (RHN) and probe the associated BSM physics through semileptonic charm decays.

Sterile neutrinos, or RHNs, are well-motivated extensions of the SM and can play an important role in addressing the origin of neutrino masses and mixing. Depending on the underlying mechanism, RHNs can have masses ranging from the sub-GeV scale to well above the electroweak scale, making them a particularly interesting target for a broad range of the energy- and intensity-frontier experiments. The simplest and widely studied realization of RHN interactions arises through mixing with SM neutrinos \cite{Schechter:1980gr,Mohapatra:1980yp,Atre:2009rg}. However, more general extensions of the SM can induce additional interactions among RHNs, SM particles, and other new degrees of freedom. 
An EFT framework provides a systematic and model-independent approach for studying these interactions. In particular,
$\nu$LEFT~\cite{Chala:2020vqp,Li:2020wxi} and 
$\nu$SMEFT~\cite{Bhattacharya:2015vja,Liao:2016qyd}, which are respective extensions of LEFT and SMEFT with additional RHNs, provide a unified framework to investigate RHN-participated processes across different energy scales and experimental observables. For hadron semileptonic decay processes involving a massive RHN ($N$) in the final state, most of the existing studies have focused on rare $B$-meson decays \cite{Cvetic:2017gkt,Kim:2019xqj,Datta:2022czw,Bernlochner:2024xiz,Becirevic:2024iyi,Das:2026uyt}. In scenarios where the invisible final state is instead composed of a massive dark fermion, analogous phenomenological investigations have been carried out in both $B\to D^*$ semileptonic transitions \cite{Kolay:2026mgv,Kolay:2026bjm} and $\Lambda_b\to\Lambda_c$ baryonic decay \cite{Sahoo:2026jmr}. In this work, we analyze all possible pseudoscalar ($P$) $\to$ pseudoscalar ($P'$)/vector ($V$) meson decays relevant to the $c\to d\ell^+N$ transitions and derive the resulting constraints on, and correlations among, the relevant $\nu$LEFT and $\nu$SMEFT Wilson coefficients (WCs), considering both the LNC and LNV interactions.

The remainder of the paper is organized as follows. In \cref{sec:pheno_framework}, we introduce the relevant LEFT and $\nu$LEFT operators and discuss their matching with SMEFT and $\nu$SMEFT operators, respectively. In \cref{sec:c2d_transition}, we present the relevant hadronic form factors and derive generic expressions of differential decay rates for the various effective operators. In \cref{sec:results}, we discuss our numerical results and, finally, we summarize our findings in \cref{sec:summary}. Appendix \ref{sec:hel_amp} collects the expressions of the helicity amplitudes relevant to $P\to P'/V$ transitions. 

\section{EFT framework}
\label{sec:pheno_framework}

\textbf{LEFT and $\nu$LEFT}:~
We begin by introducing the LEFT and $\nu$LEFT operator bases relevant for the $c \to d\ell^+ X$ ($\ell=e,\mu,~X = \nu, \bar\nu, N, \bar N$) transitions.
In this analysis, we consider both the SM-like neutrino ($X = \nu_x$), whose flavor $x$ can be either $e,~\mu,~\tau$ or a heavy sterile neutrino ($X = N$) which we take to be right-handed. Both $\nu_x$ and $N$ carry lepton number $L(\nu_x)=L(N)=+1$.
We therefore consider one type of LFC transitions, $c \to d\ell^+ \nu_{\ell}$, two types of LFV transitions $c \to d\ell^+ \nu_{x\neq\ell}$ and $c \to d\ell^+ N$, and two types of LNV transitions $c \to d\ell^+ \bar\nu_x$ and $c \to d\ell^+ \bar N$.
Considering all possible Lorentz structures, the most general effective Lagrangian describing the semileptonic decay $c \to d\ell^+ X$ can be written as follows:
\begin{align}
{\cal L}_{\text{eff}}=-\frac{4G_{F}}{\sqrt{2}}V_{cd}^*\Big[\calO_{\text{SM}}+\sum_{i}C_{i}\calO_{i}\Big]+\text{h.c},
\label{eq:lag}
\end{align}
where $G_{F}$ is the Fermi constant and $V_{cd}$ is the CKM matrix element relevant to $c \to d$ transitions. $C_i$s are the dimensionless WCs. $\calO_i$s are the higher dimensional effective operators made of SM (SM + $N$) fields for LEFT ($\nu$LEFT).
The lowest dimensional four-fermion operators relevant to the process in the context of LNC scenarios are summarized in \cref{tab:ops_LNC}.
The SM contribution corresponds to the operator $\calO_{\text{SM}}=\calO_{dc\nu\ell1}^{V,\ell}$, where the neutrino flavor (upper label $\ell$) coincides with the charged-lepton flavor.
In the LNV scenario, the neutrino fields are replaced by their charge-conjugation and corresponding operators are listed in \cref{tab:ops_LNV}.
In the above table, charge conjugation of the invisible neutrino $X$ is defined through $X^\C=C\overline{X}^{\rm T}$ with the charge conjugation matrix $C$ satisfying $C^{\rm T}=C^\dagger=-C$, $C^2=-1$, and $C\gamma_\mu C^{-1}=-\gamma_\mu^{\rm T}$.

\begin{table}[t]
\centering
\begin{tabular}{|c | c | c | c|}
\hline
\multicolumn{2}{|c|}{LEFT} & \multicolumn{2}{c|}{$\nu$LEFT} \\
\cline{1-4}
$\calO_{dc\nu\ell1}^S$ & $(\overline{d_\tL} c_\tR)(\overline{\nu_\tL}\ell_\tR)$ & $\calO_{dcN\ell1}^S$ & $(\overline{d_\tR} c_\tL)(\overline{N}\ell_\tL)$ \\
\hline
$\calO_{dc\nu\ell2}^S$ & $(\overline{d_\tR} c_\tL)(\overline{\nu_\tL}\ell_\tR)$ & $\calO_{dcN\ell2}^S$ & $(\overline{d_\tL} c_\tR)(\overline{N}\ell_\tL)$ \\
\hline
$\calO_{dc\nu\ell1}^V$ & $(\overline{d_\tL}\gamma^\mu c_\tL)(\overline{\nu_\tL}\gamma_\mu \ell_\tL)$ & $\calO_{dcN\ell1}^V$ & 
$(\overline{d_\tR}\gamma^\mu c_\tR)(\overline{N}\gamma_\mu \ell_\tR)$ \\
\hline
$\calO_{dc\nu\ell2}^V$ & $(\overline{d_\tR}\gamma^\mu c_\tR)(\overline{\nu_\tL}\gamma_\mu \ell_\tL)$ & $\calO_{dcN\ell2}^V$ & $(\overline{d_\tL}\gamma^\mu c_\tL)(\overline{N}\gamma_\mu \ell_\tR)$ \\
\hline
$\calO_{dc\nu\ell}^T$ & $(\overline{d_\tL}\sigma^{\mu\nu} c_\tR)(\overline{\nu_\tL}\sigma_{\mu\nu} \ell_\tR)$ & $\calO_{dcN\ell}^T$ & $(\overline{d_\tR}\sigma^{\mu\nu} c_\tL)(\overline{N}\sigma_{\mu\nu} \ell_\tL)$ \\
\hline
\end{tabular}
\caption{List of LNC dim-6 ($\nu$)LEFT operators contributing to $c \to d \ell^+ \nu_x(N)$ transitions \cite{Jenkins:2017jig,Li:2020wxi}.}
\label{tab:ops_LNC}
\end{table}

\begin{table}[t]
\centering
\begin{tabular}{|c | c | c | c|}
\hline
\multicolumn{2}{|c|}{LEFT} & \multicolumn{2}{c|}{$\nu$LEFT} \\
\cline{1-4}
$\tilde\calO_{dc\nu\ell1}^S$ & $(\overline{d_\tR} c_\tL)(\overline{\nu^{\C}_\tL}\ell_\tL)$ & $\tilde\calO_{dcN\ell1}^S$ & $(\overline{d_\tL} c_\tR)(\overline{N^{\C}}\ell_\tR)$ \\
\hline
$\tilde\calO_{dc\nu\ell2}^S$ & $(\overline{d_\tL} c_\tR)(\overline{\nu^{\C}_\tL}\ell_\tL)$ & $\tilde\calO_{dcN\ell2}^S$ & $(\overline{d_\tR} c_\tL)(\overline{N^{\C}}\ell_\tR)$ \\
\hline
$\tilde\calO_{dc\nu\ell1}^V$ & $(\overline{d_\tR}\gamma^\mu c_\tR)(\overline{\nu^{\C}_\tL}\gamma_\mu \ell_\tR)$ & $\tilde\calO_{dcN\ell1}^V$ & $(\overline{d_\tL}\gamma^\mu c_\tL)(\overline{N^{\C}}\gamma_\mu \ell_\tL)$ \\
\hline
$\tilde\calO_{dc\nu\ell2}^V$ & 
$(\overline{d_\tL}\gamma^\mu c_\tL)(\overline{\nu^{\C}_\tL}\gamma_\mu \ell_\tR)$ & $\tilde\calO_{dcN\ell2}^V$ & $(\overline{d_\tR}\gamma^\mu c_\tR)(\overline{N^{\C}}\gamma_\mu \ell_\tL)$ \\
\hline
$\tilde\calO_{dc\nu\ell}^T$ & $(\overline{d_\tR}\sigma^{\mu\nu} c_\tL)(\overline{\nu^{\C}_\tL}\sigma_{\mu\nu} \ell_\tL)$ & $\tilde\calO_{dcN\ell}^T$ & $(\overline{d_\tL}\sigma^{\mu\nu} c_\tR)(\overline{N^{\C}}\sigma_{\mu\nu} \ell_\tR)$ \\
\hline
\end{tabular}
\caption{List of LNV dim-6 ($\nu$)LEFT operators contributing to $c \to d \ell^+\bar\nu_x(\bar N)$ transitions.}
\label{tab:ops_LNV}
\end{table} 

\textbf{Renormalization group evolution:}~Since the LEFT and $\nu$LEFT operators are defined at the charm-quark mass ($m_c$) scale in our case, to match with the corresponding SMEFT and $\nu$SMEFT operators defined at the electroweak scale, the renormalization group (RG) evolution effect between $m_c$ and $\Lambda_{\rm EW}$ must be taken into account. The RG equations for the WCs associated with the EFT operators listed in \cref{tab:ops_LNC,tab:ops_LNV} with 1-loop QCD and QED contributions are~\cite{Jenkins:2017dyc,Li:2020wxi}
\begin{align}
\mu{d\over d\mu}C^V_A=&+3{\alpha \over 2\pi}Q_uQ_eC^V_A\;, ~~~~~~~~~~~~~~~~
C^V_A\in \left\{C_{dc\nu \ell1}^{V},C_{dc N\ell1}^{V},\tilde{C}_{dc\nu \ell1}^{V},\tilde{C}_{dc\ell N1}^{V}\right\}\;,
\notag\\
\mu{d\over d\mu}C^V_B=&-3{\alpha \over 2\pi}Q_dQ_eC^V_B\;, ~~~~~~~~~~~~~~~~
C^V_B\in \left\{C_{dc\nu \ell2}^{V},C_{dc N\ell2}^{V},\tilde{C}_{dc\nu \ell2}^{V},\tilde{C}_{dc\ell N2}^{V}\right\}\;,
\notag\\
\mu{d\over d\mu}C^S_A=&-3\left({\alpha \over 2\pi}Q_uQ_d+{\alpha_s \over 2\pi}C_F \right)C^S_A\;,  ~~
C^S_A\in \left\{C_{dc\nu \ell 2}^{S},C_{dc N\ell 2}^{S},\tilde{C}_{dc\nu \ell 2}^{S},\tilde{C}_{dc N\ell 2}^{S}\right\}\;,
\notag\\
\mu{d\over d\mu}C^S=&-3\left({\alpha \over 2\pi}Q_uQ_d+{\alpha_s \over 2\pi}C_F \right)C^S+12{\alpha \over 2\pi}\left( Q_u^2 -Q_d^2\right)C^T\;,
\notag\\
\mu{d\over d\mu}C^T=&+\left({\alpha \over 2\pi}(Q_u^2+Q_uQ_e-2Q_e^2)+{\alpha_s \over 2\pi}C_F \right)C^T+{1\over4}{\alpha \over 2\pi}\left( Q_u^2 -Q_d^2\right)C^S\;,
\label{RGeq}
\end{align}
with
\begin{align}
\begin{bmatrix}
C^S \\ C^T
\end{bmatrix}
\in
\left\{
\begin{bmatrix}
C_{dc\nu \ell 1}^{S} \\
C_{dc\nu \ell}^{T}
\end{bmatrix},
\begin{bmatrix}
C_{dcN\ell1}^{S} \\
C_{dcN\ell}^{T}
\end{bmatrix},
\begin{bmatrix}
\tilde{C}_{dc\nu \ell1}^{S} \\
\tilde{C}_{dc\nu \ell}^{T}
\end{bmatrix},
\begin{bmatrix}
\tilde{C}_{dcN\ell1}^{S} \\
\tilde{C}_{dcN\ell}^{T}
\end{bmatrix}
\right\}\;,
\end{align}
where $Q_u = 2/3$, $Q_d = -1/3$, and $Q_e = -1$ denote the electric charges of the up-type quarks, down-type quarks, and charged leptons, respectively. $C_F = (N_c^2 - 1)/2N_c$, with $N_c = 3$, is the quadratic Casimir invariant of $\rm SU(3)_c$, and $\alpha = e^2/4\pi$ ($\alpha_s = g_s^2/4\pi$) is the QED (QCD) fine-structure constant, with $e$ ($g_s$) denoting the corresponding coupling constant. The RG equations above indicate that the scalar operators $O_{dc\nu(N)\ell1}^S$ [$\tilde O_{dc\nu(N)\ell1}^S$] and the tensor operators $O_{dc\nu(N)\ell}^T$ [$\tilde O_{dc\nu(N)\ell}^T$] undergo mixing through QED corrections. Following the discussion in ref.~\cite{Li:2020wxi}, we incorporate quark and lepton threshold effects and use {\tt RunDec} package~\cite{Chetyrkin:2000yt} to solve the RG equations, the resulting numerical solutions from $\Lambda_{\rm EW}=m_W$ to the charm-mass scale are
\begin{align}
C^V_A(m_c)=&1.01 C^V_A(\Lambda_{\rm EW})\;,~~
C^V_B(m_c)=1.01C^V_B(\Lambda_{\rm EW})\;, ~~
C^S_A(m_c)=1.79C^S_A(\Lambda_{\rm EW})\;,
\notag\\
C^S(m_c)=&1.79 C^S(\Lambda_{\rm EW})-2.92\times10^{-2} C^T(\Lambda_{\rm EW})\;,
\notag\\
C^T(m_c)=&-5.14\times 10^{-4}C^S(\Lambda_{\rm EW})+0.83 C^T(\Lambda_{\rm EW})\;.
\label{eq:RG_ST}
\end{align}
We find that the scalar WC, $C^S(m_c)$, defined at the scale $m_c$, receives a few-percent contribution from the tensor WC, $C^T(\Lambda_{\rm EW})$, defined at $\Lambda_{\rm EW}$, through RG mixing effect. For low-energy observables that are sensitive to scalar operators but not to tensor operators, this mixing term plays an important role in constraining the tensor WC indirectly, via existing direct constraints on the scalar WC.

\textbf{Matching onto the SMEFT and $\nu$SMEFT}:~
The SMEFT and $\nu$SMEFT parametrize NP effects arising at energy scales well above the electroweak scale, in terms of higher-dimensional operators built from the SM fields and, in the $\nu$SMEFT~\cite{Bhattacharya:2015vja,Liao:2016qyd}, with additional RHNs $N$. For LNC processes, the leading NP effects arise from dimension-6 (dim-6)  operators, and we adopt the Warsaw basis~\cite{Grzadkowski:2010es} for the SMEFT and the basis of ref.~\cite{Liao:2016qyd} for the $\nu$SMEFT. For LNV processes with $|\Delta L|=2$, we include the relevant dim-7 operators, following refs.~\cite{Lehman:2014jma,Liao:2016hru} for the SMEFT and refs.~\cite{Liao:2016qyd,Li:2020wxi} for the $\nu$SMEFT, respectively. We keep only the operators that contribute to $c\to d\ell^+X$ transitions at the tree level after electroweak symmetry breaking. The selected operators are listed in \cref{tab:eft.ops}, grouped into LNC and LNV classes, where $p,r,s,t$ label fermion generations.

\begin{table}[t]
\centering
\resizebox{0.85\linewidth}{!}{
\renewcommand{\arraystretch}{1.2}
\begin{tabular}{|c|l|c|l|c|}
\hline
 & \multicolumn{2}{c|}{SMEFT} & \multicolumn{2}{c|}{$\nu$SMEFT} \\
\cline{2-5}
\multirow{-2}{*}{Class} & Operators & Specific form & Operators & Specific form \\
\hline
& $\calO^{(3),pr}_{Hl}$ & $(H^\dagger i \overleftrightarrow{D}_\mu^{\,I} H)(\overline{L_p} \gamma^\mu \tau^I L_r)$
& $\calO^{pr}_{HNe}$ & $(\overline{N_p} \gamma^\mu e_r)(\tilde{H}^\dagger i \overleftrightarrow{D}_\mu H)$ \\
 & $\calO^{(3),st}_{Hq}$ & $(H^\dagger i \overleftrightarrow{D}_\mu^{\,I} H)(\overline{Q_s} \gamma^\mu \tau^I Q_t)$
 & $\calO^{prst}_{duNe}$ & $(\overline{d_p} \gamma_\mu u_r)(\overline{N_s} \gamma^\mu e_t)$ \\
& $\calO^{st}_{Hud}$ & $i(\tilde{H}^\dagger D_\mu H)(\overline{u_s} \gamma^\mu d_t)$
 & $\calO^{prst}_{LNQd}$ & $\epsilon_{jk}(\overline{L_p^j} N_r)(\overline{Q_s^k} d_t)$ \\
\multirow{1}{*}{LNC} 
 & $\calO^{(3),prst}_{lq}$ & $(\overline{L_p} \gamma^\mu \tau^I L_r)(\overline{Q_s} \gamma_\mu \tau^I Q_t)$
 & $\calO^{prst}_{LdQN}$ & $\epsilon_{jk}(\overline{L_p^j} d_r)(\overline{Q_s^k} N_t)$ \\
 & $\calO^{prst}_{ledq}$ & $(\overline{L_p^j} e_r)(\overline{d_s} Q_t^j)$
 & $\calO^{prst}_{QuNL}$ & $(\overline{Q_p} u_r)(\overline{N_s} L_t)$ \\
 & $\calO^{(1),prst}_{lequ}$ & $\epsilon_{jk} (\overline{L_p^j} e_r) (\overline{Q_s^k} u_t)$
 &  & \\
 & $\calO^{(3),prst}_{lequ}$ & $\epsilon_{jk} (\overline{L_p^j} \sigma_{\mu\nu} e_r) (\overline{Q_s^k} \sigma^{\mu\nu} u_t)$
 &  &  \\
\hline
& $\calO^{pr}_{LeHD}$ & $\epsilon_{ij}\epsilon_{mn}(\overline{L^{\C,i}_p}\gamma_\mu e_r)H^j(H^m iD^\mu H^n)$~~~~~
& $\calO^{pr}_{NL1}$ & $\epsilon_{ij}(\overline{N^{\C}_p}\gamma_\mu L^i_r)(iD^\mu H^j)(H^\dagger H)$~~~~~\\
& $\calO^{prst}_{\bar dQLLH1}$ & $\epsilon_{ij}\epsilon_{mn}(\overline{d_p} Q^i_r)(\overline{L^{\C,j}_s} L^m_t)H^n$
& $\calO^{prst}_{QNLH2}$ & $\epsilon_{ij}(\overline{Q_p}\gamma_\mu Q_r^i)(\overline{N_s^{\C}} \gamma^\mu L_t^j)H$
\\
LNV & $\calO^{prst}_{\bar dQLLH2}$ & $\epsilon_{ij}\epsilon_{mn}(\overline{d_p}\sigma_{\mu\nu}Q^i_r)(\overline{L^{\C,j}_s}\sigma^{\mu\nu} L^m_t)H^n$ & $\calO^{prst}_{duNLH}$ & $\epsilon_{ij}(\overline{d_p}\gamma_\mu u_r)(\overline{N^{\C}_s} \gamma^\mu L^i_t)\tilde{H}^j$ \\
 & $\calO^{prst}_{\bar duLeH}$ & $\epsilon_{ij}(\overline{d_p} \gamma_{\mu} u_r)(\overline{L^{\C, i}_s} \gamma^{\mu} e_t)H^j$
 & $\calO^{prst}_{dQNeH}$ & $\epsilon_{ij}(\overline{d}_p Q^i_r)(\overline{N^{\C}_s}e_t)H^j$ 
\\
& $\calO^{prst}_{\bar QuLLH}$ & $\epsilon_{ij}(\overline{Q_p} u_r)(\overline{L^{\C}_s} L^i_t)H^j$
& $\calO^{prst}_{QuNeH1}$ & $(\overline{Q_p} u_r)(\overline{N^{\C}_s}e_t)H$ \\
 & &
 & $\calO^{prst}_{QuNeH2}$ & $(\overline{Q_p}\sigma_{\mu\nu}u_r)(\overline{N^{\C}_s}\sigma^{\mu\nu}e_t)H$ \\
\hline
\end{tabular} }
\caption{Relevant ($\nu$)SMEFT operators matched onto the ($\nu$)LEFT operators for the $c \to d\ell^+ X$ transition.}
\label{tab:eft.ops}
\end{table}

\begin{table}[t]
\centering
\resizebox{0.85\linewidth}{!}{
\renewcommand{\arraystretch}{1.3}
\begin{tabular}{|c| l l |}
\hline
Class & \multicolumn{2}{c|}{Matching of the WCs at the electroweak scale $\Lambda_{\rm EW}$}
\\
\hline
LNC & $C_{dc\nu \ell1}^{S,x}=-\frac{V_{i1}^*v^2}{2V_{cd}^*\Lambda^2}C_{lequ}^{(1),x \ell i 2} $
& $C_{dc\nu \ell2}^{S,x}=-\frac{v^2}{2V_{cd}^* \Lambda^2}C_{ledq}^{x \ell 12}$
\\
$\nu\ell$ case & $C_{dc\nu\ell1}^{V,x}=-
\frac{v^2}{V_{cd}^* \Lambda^2}\big(V_{i1}^*C^{(3),x \ell i 2}_{lq}-V_{i1}^*C^{(3),i2}_{Hq} \delta^{x\ell}-V_{cd}^*C_{Hl}^{(3), x \ell}\big)$~~~~~
&
$C_{dc\nu \ell2}^{V,x}=\frac{v^2}{2V_{cd}^* \Lambda^2}C^{21*}_{Hud} \delta^{x\ell} $ 
\\
& $C_{dc\nu\ell}^{T,x}= -\frac{V_{i1}^* v^2}{2V_{cd}^*\Lambda^2} C_{lequ}^{(3),x \ell i2}$
&
\\
\hline
LNC & $C_{dcN\ell 1}^{S,x}=\frac{v^2}{2V_{cd}^* \Lambda^2}\big(C_{LNQd}^{\ell x 21 *} - {1\over 2}C_{LdQN}^{\ell12x*} \big)$
& $C_{dcN\ell2}^{S,x}=-\frac{V_{i1}^* v^2}{2V_{cd}^* \Lambda^2}C_{QuNL}^{i2x \ell}$
\\
$N\ell$ case & $C_{dcN\ell1}^{V,x}=-\frac{v^2}{2 V_{cd}^* \Lambda^2}C_{duNe}^{12x \ell}$
&
$C_{dcN\ell2}^{V,x}=\frac{v^2}{2\Lambda^2}C^{x \ell}_{HNe}$
\\
 & $C_{dcN\ell}^{T,x}=-\frac{v^2}{16 V_{cd}^* \Lambda^2 }C_{LdQN}^{\ell12x*}$
 &
 \\
\hline
LNV & $\tilde{C}_{dc\nu\ell1}^{S,x}=-\frac{v^3}{2\sqrt{2}V_{cd}^* \Lambda^3}C_{\bar dQLLH1}^{12\ell x}$
&  $\tilde{C}_{dc\nu\ell2}^{S,x}= -\frac{V_{i1}^* v^3}{2\sqrt{2}V_{cd}^* \Lambda^3}C_{\bar QuLLH}^{i2\ell x}$
\\
$\nu\ell$ case 
& $\tilde{C}_{dc\nu\ell1}^{V,x}=
-\frac{v^3}{2\sqrt{2}V_{cd}^* \Lambda^3}C_{\bar duLeH}^{12x \ell}$
&
$\tilde{C}_{dc\nu\ell2}^{V,x}=
-\frac{v^3}{2\sqrt{2}\Lambda^3}C^{x \ell}_{LeHD}$
\\
& $\tilde{C}_{dc\nu\ell}^{T,x}=
\frac{v^3}{2\sqrt{2}V_{cd}^* \Lambda^3}C_{\bar dQLLH2}^{12\ell x}$
&
\\
\hline
LNV & $\tilde{C}_{dcN\ell1}^{S,x}= -\frac{V_{i1}^* v^3}{2\sqrt{2}V_{cd}^* \Lambda^3}C_{QuNeH1}^{i2x\ell} $
&  $\tilde{C}_{dcN\ell2}^{S,x}=
-\frac{v^3}{2\sqrt{2} V_{cd}^* \Lambda^3}C_{dQNeH}^{12x \ell}$
\\
$N\ell$ case & $\tilde{C}_{dcN\ell1}^{V,x}=
-\frac{v^3}{2\sqrt{2}V_{cd}^* \Lambda^3}\left(V_{i1}^*C_{QNLH2}^{i2x\ell}+V_{cd}^*C^{x \ell}_{NL1}\right)$
&
$\tilde{C}_{dcN\ell2}^{V,x}=
\frac{v^3}{2\sqrt{2}V_{cd}^* \Lambda^3}C_{duNLH}^{12x \ell}$\\
& $\tilde{C}_{dcN\ell}^{T,x}=
-\frac{V_{i1}^* v^3}{2\sqrt{2}V_{cd}^* \Lambda^3}C_{QuNeH2}^{i2x \ell}$
&
 \\
\hline
\end{tabular}}
\caption{WCs in ($\nu$)LEFT are given in terms of those in ($\nu$)SMEFT at the electroweak scale $\Lambda_{\rm EW}$. The corresponding operators associated with the above ($\nu$)SMEFT WCs are collected in \cref{tab:eft.ops}. The CKM matrix elements are denoted as $V_{11}=V_{ud}$, $V_{21}=V_{cd}$, and $V_{31}=V_{td}$.}
\label{tab:wc.matching}
\end{table}

In order to evaluate constraints on NP at electroweak scale, the LEFT and $\nu$LEFT WCs must be matched onto their SMEFT and $\nu$SMEFT counterparts at $\mu = m_W$, respectively. The corresponding tree-level matching relations to linear order in the $(\nu)$SMEFT WCs for both LNC and LNV cases are collected in \cref{tab:wc.matching}. 
For convenience, we factor out the NP scale $\Lambda$, rendering the ($\nu$)SMEFT WCs dimensionless.
Here, $v = (\sqrt{2} G_F)^{-1/2} \simeq 246$ GeV denotes the SM Higgs vacuum expectation value (vev), and $V$ is the unitary matrix relating the flavor-eigenstate left-handed down-type quarks $d_\tL^\prime$ to the mass-eigenstate ones $d_\tL$, through $d_\tL^\prime = V d_\tL$. We work in a basis in which the flavor and mass eigenstates of the charged leptons, the left-handed up-type quarks, and the right-handed quarks coincide. In this basis, the matrix $V$ is simply the CKM matrix.
Note that the SM contribution to the matching arises solely through the LNC operator ${\cal O}_{dc\nu\ell 1}^V$, with WC $C_{dc\nu\ell 1,\rm SM}^{V,x} =\delta_{x\ell}$, which has been explicitly separated from the NP sector in~\cref{eq:lag}.

\section{Semileptonic $c \to d$ transitions}
\label{sec:c2d_transition}

In this work, we focus on nine meson-to-meson channels related to $c \to d \ell^+ X$ transitions in each charged lepton case $\ell=e$ or $\mu$, including five $P \to P'$ processes $D^0\to \pi^-\ell^+ X$, $D^+\to (\pi^0,\eta,\eta')\ell^+ X$, and $D_s^+\to K^{0}\ell^+ X$, and four $P \to V$ processes $D^0\to \rho^-\ell^+ X$, $D^+\to (\rho^0,\omega)\ell^+ X$, and $D_s^+\to K^{*0}\ell^+ X$, respectively. In the following, we discuss the relevant form factors, numerical inputs, and differential distributions associated with these nine channels.
Since the five operators for each of the transitions $c\to d \ell^+ \nu_x$, $c\to d \ell^+ \bar\nu_x$, and $c\to d\ell^+ \bar N$ are related to the corresponding operators for $c\to d\ell^+ N$ by the replacements $(\tL,N)\leftrightarrow (\tR,\nu_\tL)$, $N\leftrightarrow \nu_\tL^\C$, and $(\tL,N)\leftrightarrow (\tR,N^\C)$, respectively, their decay rates can be obtained from those for  $c\to d\ell^+ N$ by making appropriate replacements of the WCs and sending $m_N\to0$ when necessary. 
We therefore focus on the calculation for the $c\to d\ell^+ N$ channels, and give the replacement rules for the other cases at the end.

\subsection{$P \to P'$ transition}

The hadronic transition is encoded in universal heavy-to-light form factors that capture the underlying nonperturbative QCD effects. For the $P \to P'$ transitions, the nonvanishing hadronic matrix elements are given by
\begin{align}
\langle P'(k)|\bar dc|P(p)\rangle
&=\frac{m_{P}^{2}-m_{P'}^{2}}{m_{c}-m_{d}}f_{0}(q^2),
\notag\\
\langle P'(k)|\bar d\gamma^{\mu}c|P(p)\rangle
&= \Big[(p+k)^{\mu}-\frac{m_{P}^{2}-m_{P'}^{2}}{q^{2}}q^{\mu}\Big]f_{+}(q^2) +\frac{m_{P}^{2}-m_{P'}^{2}}{q^{2}}q^{\mu} f_{0}(q^2),
\notag\\
\langle P'(k)|\bar d \sigma^{\mu\nu} c|P(p)\rangle
&= -i(p^{\mu}k^{\nu}-p^{\nu} k^{\mu})\frac{2f_{T}(q^2)}{m_{P}+m_{P'}},
\label{eq:matrix_amp}
\end{align}
where $q^{\mu} = (p - k)^{\mu}$. The strong-interaction effects are encapsulated in three QCD form factors, $f_{+}(q^{2})$, $f_{0}(q^{2})$, and $f_T(q^2)$, two of which satisfy the kinematic constraint $f_{+}(0) = f_{0}(0)$. Here, $m_{q}$ denotes the quark masses. For the $D \to\pi$ form factors, we use the lattice QCD (LQCD) results \cite{Lubicz:2017syv, Lubicz:2018rfs}, with each form factor written as
\begin{align}
f_{+}(q^{2})=&\frac{f(0)+c_{+}(z-z_{0})(1+\frac{z+z_{0}}{2})}{1-P_Vq^{2}},
\notag\\
f_{0}(q^{2})=&\frac{f(0)+c_{0}(z-z_{0})(1+\frac{z+z_{0}}{2})}{1-P_S q^{2} },
\notag\\
f_{T}(q^{2})=&\frac{f_{T}(0)+c_{T}(z-z_{0})(1+\frac{z+z_{0}}{2})}{1-P_{T}q^{2}},
\label{eq:FF_D2pi}
\end{align}
where $z$ and $z_0$ are defined as
\begin{align}
z=z(q^2)=\frac{\sqrt{t_{+}-q^{2}}-\sqrt{t_{+}-t_{0}}}{\sqrt{t_{+}-q^{2}}+\sqrt{t_{+}-t_{0}}},~~
z_0 =z(q^2=0),
\end{align}
with $t_{+} $ and $t_0$ given by
\begin{align}
t_{+}=(m_{D}+m_{\pi})^{2},\,\,\,t_{0}=(m_{D}+m_{\pi})(\sqrt{m_{D}}-\sqrt{m_{\pi}})^{2}.
\end{align}
The numerical values of the fitted parameters in \cref{eq:FF_D2pi} are tabulated in \cref{tab:FF_D2Pi}. We note that, in the isospin-symmetric limit, the form factors for $D^+\to\pi^0$ and $D^0\to\pi^-$ transitions are identical, and hence the same LQCD form factor results can be used for both transitions. However, the hadronic matrix element for 
$D^+\to\pi^0$ transition receives an additional Clebsch--Gordan factor of $-1/\sqrt{2}$ due to the quark content of the neutral pion, 
$\pi^0=(u\bar{u}-d\bar{d})/\sqrt{2}$. Therefore, an additional $-1/\sqrt{2}$ factor should be included in the $D^+\to\pi^0$ transition amplitude by hand.

\begin{table}[!t]
\renewcommand{\arraystretch}{1.1}
\begin{center}
\begin{tabular}{|c|c|c|c|c|c|c|c|}
\hline
\multicolumn{3}{|c|}{$f_+$} 
& \multicolumn{2}{c|}{$f_0$} 
& \multicolumn{3}{c|}{$f_T$} 
\\
\cline{1-8}
$f(0)$ & $c_+$ & $P_V$ (GeV)$^{-2}$ 
& $c_0$ & $P_S$ (GeV)$^{-2}$ 
& $f_T(0)$ & $c_T$ & $P_T$ (GeV)$^{-2}$ \\
\hline
0.6117 (354) & $-$1.985 (347) & 0.1314 (127) 
& $-$1.188 (256) & 0.0342 (122) 
& 0.5063 (786) & $-$1.10 (1.03) & 0.1461 (681) \\
\hline
\end{tabular}
\caption{Fit parameters for $D \rightarrow \pi$ form factors in the $z$-series expansion \cite{Lubicz:2017syv,Lubicz:2018rfs}.}
\label{tab:FF_D2Pi}
\end{center}
\end{table}

\begin{table}[t]
\renewcommand{\arraystretch}{1.1}
\begin{center}
\begin{tabular}{|c| c c |c| c|}
\hline
Transition & \multicolumn{2}{ c }{$F(0)$} & $a_F$ & $b_F$ \\
\hline
\multirow{2}{*}{$D_s \rightarrow K$}
 & $f_+$ & $0.82^{+0.08}_{-0.07}$ & $1.11^{-0.04}_{+0.07}$ & $0.49^{-0.05}_{+0.06}$ \\
 & $f_0$ & $0.82^{+0.08}_{-0.07}$ & $0.53^{-0.03}_{+0.04}$ & $-0.07^{-0.04}_{+0.04}$ \\
\hline
\multirow{2}{*}{$D \rightarrow \eta_q$}
 & $f_+$ & $0.56^{+0.06}_{-0.05}$ & $1.25^{-0.04}_{+0.05}$ & $0.42^{-0.06}_{+0.05}$ \\
 & $f_0$ & $0.56^{+0.06}_{-0.05}$ & $0.65^{-0.01}_{+0.02}$ & $-0.22^{-0.03}_{+0.02}$ \\
\hline
\multirow{2}{*}{$D_s \rightarrow \eta_s$}
 & $f_+$ & $0.61^{+0.06}_{-0.05}$ & $1.20^{-0.02}_{+0.03}$ & $0.38^{-0.01}_{+0.01}$ \\
 & $f_0$ & $0.61^{+0.06}_{-0.05}$ & $0.64^{-0.01}_{+0.02}$ & $-0.18^{+0.04}_{-0.03}$ \\
 \hline
\end{tabular}
\caption{Parameters in the form factors in \cref{eq:lcsr_FF} for $D_s\to K$, $D\to \eta_q$, and  $D\to \eta_s$ \cite{Wu:2006rd}.}
\label{tab:FF_DsD}
\end{center}
\end{table}

For the remaining three $P \to P'$ transitions, i.e., $D_s^+ \to K^0$ and $D^+ \to (\eta,~\eta^{\prime})$, LQCD determinations of the corresponding form factors are not yet available. We therefore rely on results obtained using alternative methods. In this work, we adopt the light-cone sum rule (LCSR) results~\cite{Wu:2006rd}, based on the heavy quark effective theory framework. To describe the $q^{2}$ dependence of the form factors over the entire kinematically accessible region, we employ a double-pole parametrization~\cite{Wu:2006rd}:
\begin{eqnarray}
F(q^{2})=\frac{F(0)}{1-a_F\frac{q^{2}}{m_{D}^{2}}+b_F\left(\frac{q^{2}}{m_{D}^{2}}\right)^2},
\label{eq:lcsr_FF}
\end{eqnarray}
where $F(q^{2})$ can be any of the form factors $f_+$, $f_0$, and $f_T$. The parameters of the form factors are tabulated in \cref{tab:FF_DsD}, for the flavor states $\eta_q=(\bar{u}u+\bar{d}d)/\sqrt{2}$ and $\eta_s=\bar{s}s$ in the case of $\eta$ mesons, which are related to the physical $\eta$ and $\eta'$ states by
\begin{equation}
\begin{pmatrix} \eta \\ \eta' \end{pmatrix}
=
\begin{pmatrix} \cos\theta_p & -\sin\theta_p \\ \sin\theta_p & \cos\theta_p \end{pmatrix}
\begin{pmatrix} \eta_q \\ \eta_s \end{pmatrix}.
\label{eq:eta_mix}
\end{equation}
The most recent BESIII measurement gives the mixing angle $\theta_p=39.8\degree \pm0.8\degree_{{\text{stat}}}\pm0.3\degree_{\text{syst}}$ \cite{BESIII:2024njj}.

With the help of \texttt{FeynCalc} package~\cite{Mertig:1990an, Shtabovenko:2016sxi},
the differential decay rate for the process $P\rightarrow P' \ell^+ N$  with respect to the di-lepton invariant mass square, $q^2$, is computed to take the form
\begin{align}
\frac{d\Gamma(P\to P'\ell^+N)}{dq^2}
&=\frac{G_F^2|V_{cd}|^2}{192\pi^3 m_P^3}
\sqrt{\lambda\left(m_P^2,m_{P'}^2,q^2\right)
\lambda\left(q^2,m_\ell^2,m_N^2\right)}
\notag \\
&\times\Big\{\big|C^{V,x}_{dcN\ell1}+C^{V,x}_{dcN\ell2}\big|^2
\big(K_l \tilde{H}_{V,0}^2+K_t \tilde{H}_{V,t}^2\big)
\notag \\
&
+\frac{1}{2} \big(3 K_l - K_t \big)
\big|C^{S,x}_{dcN\ell1}+C^{S,x}_{dcN\ell2}\big|^2 \tilde{H}_S^2 
\notag\\
&+8 \big(K_l+K_t \big)|C^{T,x}_{dcN\ell}|^2 \tilde{H}_T^2
\notag\\
&-3\frac{m_\ell}{\sqrt{q^2}}\frac{q^2-m_\ell^2+m_N^2}{q^2}
\Big[ \Re\big[\big(C^{V,x}_{dcN\ell1}+C^{V,x}_{dcN\ell2}\big)\big(C^{S,x}_{dcN\ell1}+C^{S,x}_{dcN\ell2}\big)^{*}\big] \tilde{H}_S \tilde{H}_{V,t}
\notag\\
&+ 4 \Re\big[\big(C^{V,x}_{dcN\ell1}+C^{V,x}_{dcN\ell2}\big)C^{T,x,*}_{dcN\ell}\big] \tilde{H}_T \tilde{H}_{V,0} \Big] \Big\},
\label{eq:P2P_diff_rate}
\end{align}
with
\begin{align}
K_l(q^2) \equiv \frac{2q^4-q^2(m_\ell^2+m_N^2)-(m_\ell^2-m_N^2)^2}{2q^4},~ 
K_t(q^2) \equiv \frac{3[q^2(m_\ell^2+m_N^2)-(m_\ell^2-m_N^2)^2]}{2q^4},
\label{eq:KlKt}
\end{align}
and $\lambda(x,y,z)=x^2+y^2+z^2-2(xy+yz+zx)$ is the triangle function. $m_{P(P')}$ and $m_{\ell}$ are the masses of $P~(P')$ meson and charged lepton, respectively.  The kinematic allowed range of $q^2$ is $(m_\ell+m_N)^2 \leq q^2 \leq (m_P-m_{P'})^2$. The expressions of the helicity amplitudes $\{\tilde{H}_{V,0},\tilde{H}_{V,t},\tilde{H}_{S},\tilde{H}_{T}\}$ in \cref{eq:P2P_diff_rate} are provided in \cref{eq:HampP2P} of Appendix \ref{sec:hel_amp}. 
For the other three types of processes, they can be directly obtained by the following replacements:
\begin{align}
P\to P'\ell^+ \nu_x:\,& 
(C_{dcN\ell 1,2}^{S,x}, C_{dcN\ell 1}^{V,x}, C_{dcN\ell 2}^{V,x}, C_{dcN\ell}^{T,x}, m_N)\to 
(C_{dc\nu\ell 1,2}^{S,x}, 
\delta_{x\ell}+C_{dc\nu\ell 1}^{V,x},
C_{dc\nu\ell 2}^{V,x}, C_{dc\nu\ell}^{T,x}, 0),
\notag\\
P\to P'\ell^+ \bar{\nu}_x:\,& 
(C_{dcN\ell 1,2}^{S,x}, C_{dcN\ell 1}^{V,x}, C_{dcN\ell 2}^{V,x}, C_{dcN\ell}^{T,x}, m_N)\to 
(\tilde{C}_{dc\nu\ell 1,2}^{S,x}, \tilde{C}_{dc\nu\ell 1}^{V,x}, \tilde{C}_{dc\nu\ell 2}^{V,x}, \tilde{C}_{dc\nu\ell}^{T,x}, 0),
\notag\\
P\to P'\ell^+ \bar{N}:\,& 
(C_{dcN\ell 1,2}^{S,x}, C_{dcN\ell 1}^{V,x}, C_{dcN\ell 2}^{V,x}, C_{dcN\ell}^{T,x}) \to 
(\tilde{C}_{dcN\ell 1,2}^{S,x}, \tilde{C}_{dcN\ell 1}^{V,x}, \tilde{C}_{dcN\ell 2}^{V,x}, \tilde{C}_{dcN\ell}^{T,x}).
\label{eq:WC_rep_P2P}
\end{align}
In particular, the LFC SM-like processes correspond to the first line with $x=\ell$ of \cref{eq:WC_rep_P2P}.

\subsection{$P \to V$ transition}

The nonvanishing hadronic matrix elements of $P\to V$ transition in terms of eight form factors are expressed as
\begin{align}
\langle V(k) | {\bar d} \gamma_5c | P(p) \rangle  =&  
- i \epsilon_{V,\nu}^* q^\nu {2 m_V \over m_d + m_{c}} A_0,  
\notag\\
\langle V(k) | {\bar d} \gamma^\mu c | P(p) \rangle  =&  
 \epsilon^{\mu \nu \rho \sigma} \epsilon_{V,\nu}^* p_\rho k_\sigma \frac{2}{m_P+m_V}V_0,
\notag \\
\langle V(k) | {\bar d} \gamma^\mu \gamma_5 c | P(p) \rangle  =&   
i \epsilon_{V,\nu}^* \left[ g^{\mu \nu}(m_P+m_V)A_1 - \frac{(p+k)^\mu q^\nu}{m_P+m_V} A_2
- q^\mu q^\nu \frac{2m_V}{q^2} (A_3 - A_0) \right],
\notag\\
\langle V(k) | {\bar d} \sigma_{\mu \nu}  c | P(p) \rangle  = &
i \epsilon_{\mu \nu  \rho  \sigma} \epsilon_{V,\alpha}^* 
\left\{ g^{\alpha \rho}(p+k)^\sigma T_1  
- g^{\alpha \rho }q^\sigma {m_P^2 - m_V^2 \over q^2} (T_1 - T_2)
\right.
\notag\\
& +  \left. 2 q^\alpha p^\rho k^\sigma 
 \left[ {1\over m_P^2 - m_V^2} T_3 - {1 \over q^2 }(T_1 - T_2) \right]
 \right\},
\end{align}
where the pseudoscalar, vector, axial-vector, and tensor form factors are functions of $q^2$ with $q=p-k$, which we leave implicit for brevity. In ref.~\cite{Wu:2006rd}, the term related to $A_3-A_0$ in the axial-vector matrix element is parametrized by a single form factor $\tilde A_3$, and the two are related via the relation $(2m_V/q^2)(A_3-A_0)=\tilde{A}_3/(m_P+m_V)$\footnote{This relation is not taken into account in ref.~\cite{Leng:2020fei}, where $\tilde{A}_3$ is identified directly with $A_3$.}.
Since their LCSR results are given in terms of $A_{1,2}$ and $\tilde A_3$, 
we replace the pseudoscalar form factor $A_{0}$ and the axial-vector form factor $A_3$ as follows, through the use of equations of motion~\cite{He:2022ljo,Wu:2006rd} 
\begin{align}
A_{0}(q^2)=&\frac{1}{2m_{V}}\Big[(m_{P}+m_{V})A_{1}(q^2)-(m_{P}-m_{V})A_{2}(q^2)
-\frac{q^2}{m_{P}+m_{V}}\tilde{A}_{3}(q^2)\Big].
\nonumber\\
A_3(q^2) =&\frac{m_P+m_V}{2m_V} A_1(q^2) - \frac{m_P-m_V}{2m_V} A_2(q^2).
\end{align}
The tensor form factors for the $P \to V$ transition can be expressed in terms of the vector and axial-vector form factors $V_0$, $A_1$, $A_2$, and $\tilde{A}_3$. The corresponding relations are given as follows~\cite{Wu:2006rd}:
\begin{align}
\begin{split}
T_1(q^2) &= \frac{m_P^2 - m_V^2 + q^2}{2 m_P} \frac{V_0(q^2)}{m_P + m_V} + \frac{m_P + m_V}{2 m_P} A_1(q^2) ,\\
T_2(q^2) &= \frac{2}{m_P^2 - m_V^2} \Bigg[ \frac{(m_P - y)(m_P + m_V)}{2} A_1(q^2) +  \frac{m_P (y^2 - m_V^2)}{m_P + m_V} V_0(q^2) \Bigg] ,\\
T_3(q^2) &= -\frac{m_P + m_V}{2 m_P} A_1(q^2) + \frac{m_P - m_V}{2 m_P} \big[ A_2(q^2) - \tilde{A}_3(q^2)\big] + \frac{m_P^2 + 3 m_V^2 - q^2}{2 m_P (m_P + m_V)} V_0(q^2),
\end{split}
\end{align}
where  $y=(m_P^2 + m_V^2 - q^2)/(2 m_P)$.

\begin{table}[t]
\begin{center}
\begin{tabular}{|c|c |c |c|}
\hline
 &$\hspace{1.15cm}F(0)\hspace{1.15cm}$& $\hspace{1.15cm}a_F\hspace{1.15cm}$ &$\hspace{1.15cm}b_F\hspace{1.15cm}$ \\
\hline
 $A_{1}^{D_{s} \to K^{*}}$ & $0.589^{+0.040}_{-0.042}$ & $0.56^{-0.02}_{+0.02}$&$-0.12^{+0.03}_{-0.02}$  \\
 $A_{2}^{D_{s} \to K^{*}}$ & $0.315^{+0.024}_{-0.018}$ & $0.15^{+0.22}_{-0.14}$&$0.24^{-0.94}_{+0.83}$  \\
 $\tilde{A}_{3}^{D_{s} \to K^{*}}$ & $-0.675^{+0.027}_{-0.037}$ & $0.48^{-0.11}_{+0.13}$&$-0.14^{+0.18}_{-0.17}$ \\
 $V_0^{D_{s} \to K^{*}}$ & $0.771^{+0.049}_{-0.049}$ & $1.08^{-0.02}_{+0.02}$&$0.13^{-0.03}_{-0.02}$ \\
 \hline
 $A_{1}^{D\to \rho}$ & $0.599^{+0.035}_{-0.030}$ & $0.44^{-0.06}_{+0.10}$&$0.58^{-0.04}_{+0.23}$  \\
 $A_{2}^{D\to \rho}$ & $0.372^{+0.026}_{-0.031}$ & $1.64^{-0.16}_{+0.10}$&$0.56^{-0.28}_{+0.04}$ \\
 $\tilde{A}_{3}^{D\to \rho}$ & $-0.719^{+0.055}_{-0.066}$ & $1.05^{+0.15}_{-0.15}$&$1.77^{-0.11}_{+0.20}$ \\
 $V_0^{ D\to \rho}$ & $0.801^{+0.044}_{-0.036}$ & $0.78^{-0.20}_{+0.24}$&$2.61^{+0.29}_{-0.04}$ \\
 \hline
 $A_{1}^{D\to \omega }$ & $0.556^{+0.033}_{-0.028}$ & $0.45^{-0.05}_{+0.09}$&$0.54^{-0.10}_{+0.17}$  \\
 $A_{2}^{D\to \omega }$ & $0.333^{+0.026}_{-0.030}$ & $1.67^{-0.15}_{+0.09}$&$0.44^{-0.29}_{+0.05}$ \\
 $\tilde{A}_{3}^{D\to \omega }$ & $-0.657^{+0.053}_{-0.063}$ & $1.07^{+0.17}_{-0.14}$&$1.77^{+0.14}_{+0.07}$ \\
 $V_0^{ D\to \omega }$ & $0.742^{+0.041}_{-0.034}$ & $0.79^{-0.20}_{+0.22}$&$2.52^{+0.28}_{-0.13}$ \\
\hline
\end{tabular}
\caption{Parameters in the form factors in \cref{eq:lcsr_FF} for $P\to V$ transitions \cite{Wu:2006rd}.}
\label{tab:lcsr_FF_PtoV}
\end{center}
\end{table}

There are four $P\to V$ processes related to $c\to d \ell^+ X$ transition, including $D^0\to \rho^-\ell^+ X$, $D^+\to (\rho^0,\omega)\ell^+ X$, and $D_s^+\to K^{*0}\ell^+ X$. Since LQCD determinations of the corresponding form factors are not yet available, we employ the LCSR results.  We consider the double-pole parametrization given in \cref{eq:lcsr_FF} to calculate form-factor values. Here, $F_i$ generically denotes any of the form factors $A_1$, $A_2$, $\tilde{A}_3$, and $V_0$. The corresponding fitted parameter values are tabulated in \cref{tab:lcsr_FF_PtoV}. The $D^0\to\rho^-$ and $D^+\to \rho^0$ transitions share the same set of parameters due to isospin symmetry, up to a global Clebsch--Gordan factor of $1/\sqrt{2}$ for the $\rho^0$ mode.
The expression of the differential decay rate for the $P \to V \ell^+ N$ process is given by
\begin{align}
\frac{d\Gamma(P\to V\ell^+N)}{dq^2}&=\frac{G_F^2|V_{cd}|^2}{192\pi^3m_P^3}
\sqrt{\lambda(m_P^2,m_V^2,q^2)\lambda(q^2,m_\ell^2,m_N^2)}
\notag\\
&\times\Big\{\big(|C^{V,x}_{dcN\ell1}|^2+|C^{V,x}_{dcN\ell2}|^2\big)\big[K_l\big(H_{V,+}^2+H_{V,-}^2+H_{V,0}^2\big)+K_t\,H_{V,t}^2\big]
\notag\\
&-2\Re\big(C^{V,x}_{dcN\ell1}C^{V,x,*}_{dcN\ell2}\big)\big[K_l\big(H_{V,0}^2+2H_{V,+}H_{V,-}\big)+K_t\,H_{V,t}^2\big]
\notag\\
&+\frac{1}{2}\big(3K_l - K_t\big)|C^{S,x}_{dcN\ell1}-C^{S,x}_{dcN\ell2}|^2H_S^2
\notag\\
&+8\big(K_l + K_t\big) |C^{T,x}_{dcN\ell}|^2\big(H_{T,+}^2+H_{T,-}^2+H_{T,0}^2\big)
\notag\\
&-3\frac{m_\ell}{\sqrt{q^2}}\frac{q^2-m_\ell^2+m_N^2}{q^2} 
\Big[ \Re\big[(C^{V,x}_{dcN\ell1}-C^{V,x}_{dcN\ell2})(C^{S,x}_{dcN\ell1}-C^{S,x}_{dcN\ell2})^*\big]H_SH_{V,t}
\notag\\
&-4\Re\big(C^{V,x}_{dcN\ell1}C^{T,x,*}_{dcN\ell}\big)\big(H_{T,0}H_{V,0}+H_{T,+}H_{V,-}-H_{T,-}H_{V,+}\big)
\notag\\
&+4\Re\big(C^{V,x}_{dcN\ell2}C^{T,x,*}_{dcN\ell}\big)\big(H_{T,0}H_{V,0}+H_{T,+}H_{V,+}-H_{T,-}H_{V,-}\big) \Big]
\Big\},
\label{eq:P2V_diff_rate}
\end{align}
where $m_V$ is the mass of the $V$ meson and $(m_\ell+m_N)^2\leq q^2\leq(m_P-m_V)^2$. 
$K_l$ and $K_t$ are defined in \cref{eq:KlKt}.
The expressions of the helicity amplitudes in \cref{eq:P2V_diff_rate} are provided in \cref{eq:HampP2V} of Appendix \ref{sec:hel_amp}. 
The rates for the other three processes, $P \to V \ell^+ \nu_x$, $P \to V \ell^+ \bar{\nu}_x$, and $P \to V \ell^+ \bar{N}$, follow from the same replacements as in \cref{eq:WC_rep_P2P}. 

\subsection{The $q^2$ distributions}
\label{sec:q2_dist}

The differential $q^2$ distribution of the dilepton system is a useful observable for probing the dynamics of three-body decays. In particular, its shape can reveal characteristic features of the underlying interactions when one or more final-state particles are invisible. Motivated by this, we investigate the $q^2$ distributions for the $c \to d$ transitions with an invisible particle, $P(p)\to P'/V(k)+\ell^+(k_1)+X(k_2)$. Here, $q^2$ is defined as $q^2\equiv (p-k)^2=(k_1+k_2)^2$, which corresponds to the invariant mass squared of the di-lepton ($\ell^+X$) system.  

\begin{figure}[t]
\centering
\includegraphics[width=0.327\textwidth]{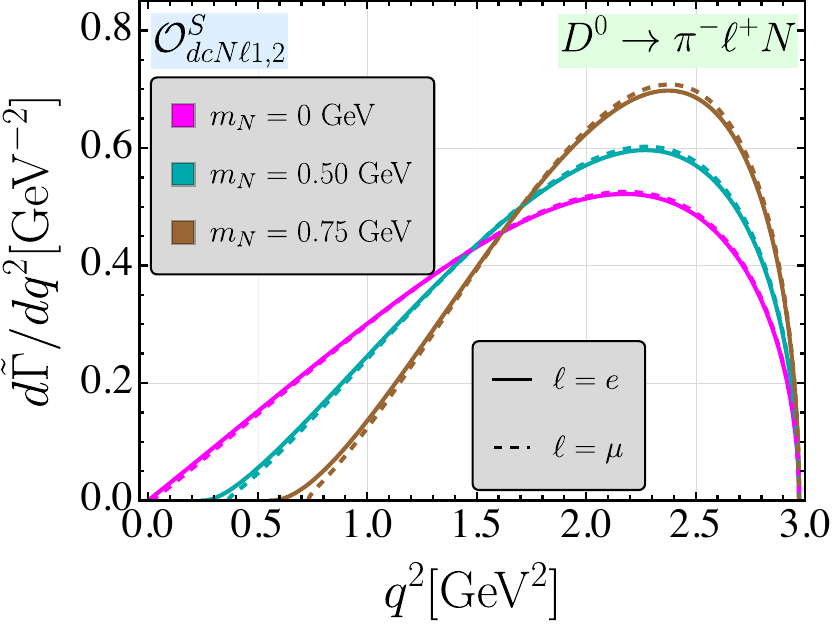} 
\includegraphics[width=0.327\textwidth]{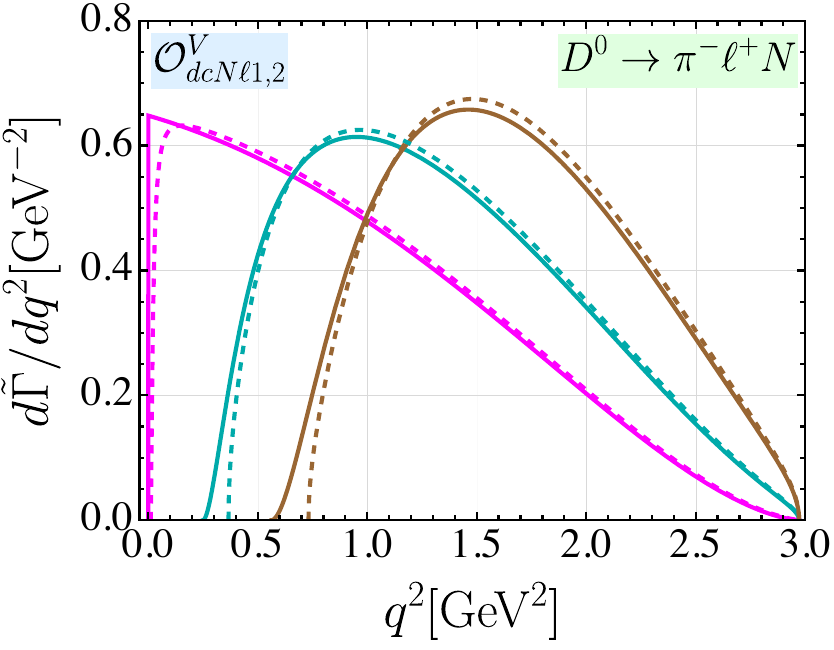} 
\includegraphics[width=0.327\textwidth]{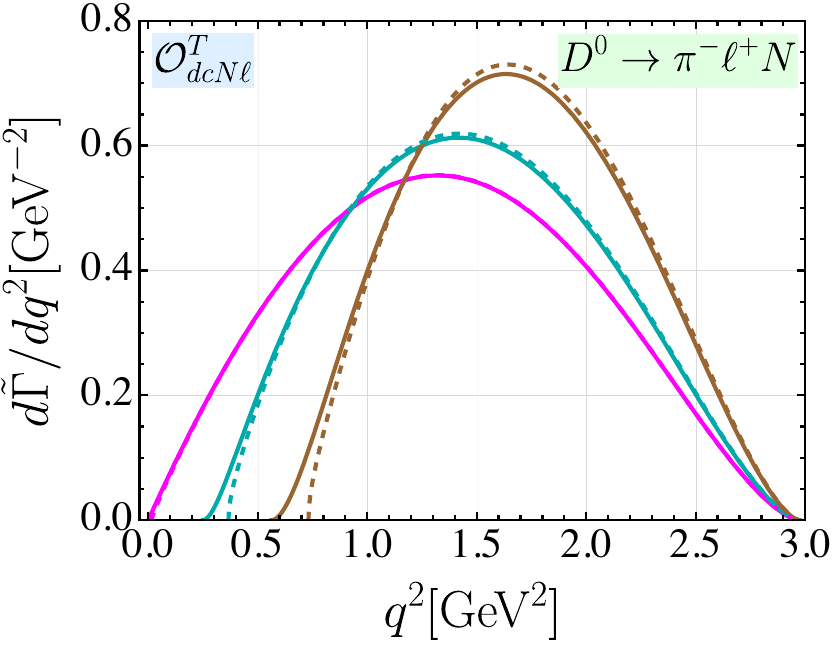} \\
\includegraphics[width=0.327\textwidth]{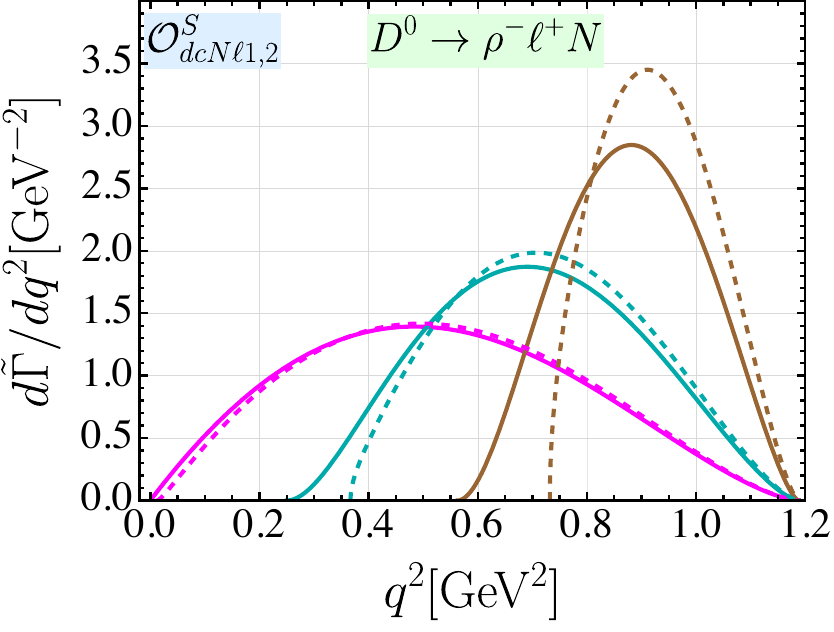}
\includegraphics[width=0.327\textwidth]{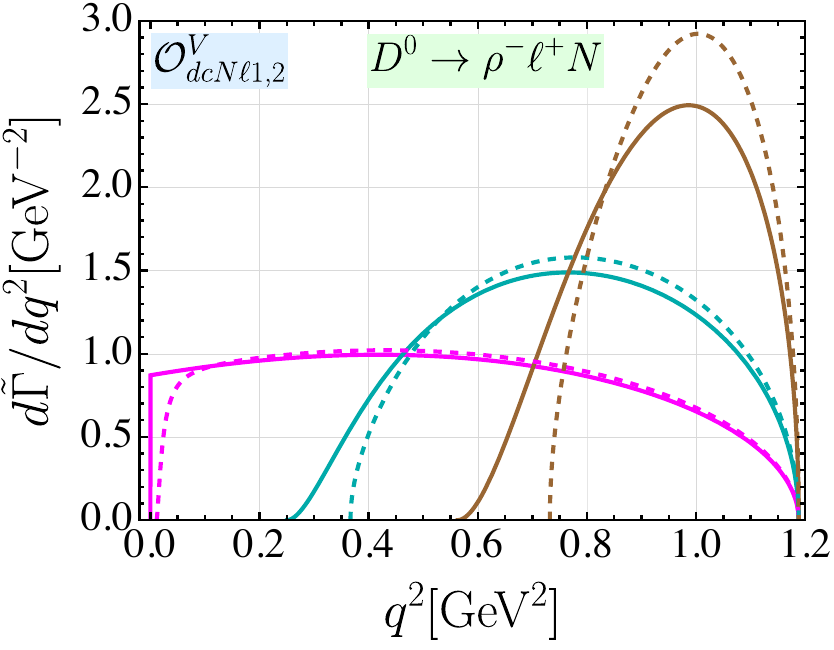}
\includegraphics[width=0.327\textwidth]{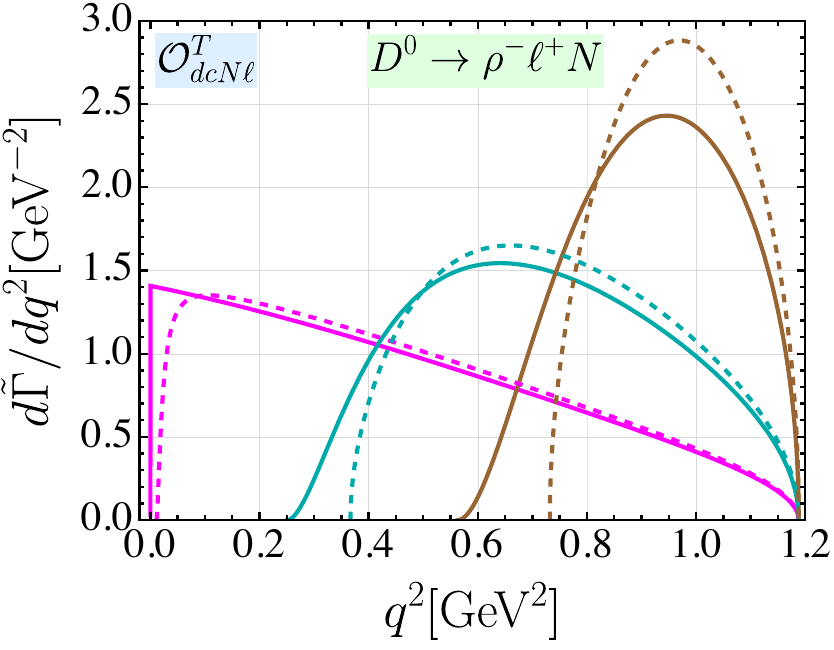}
\caption{Normalized differential decay rate, $d\tilde{\Gamma}/dq^2$, as a function of $q^2$ for the processes $D^0\to\pi^-\ell^+X$ (upper panels) and $D^0\to\rho^-\ell^+X$ (lower panels). The left, middle, and right panels correspond to the scalar, vector, and tensor quark-current operators, respectively.}
\label{fig:diff_dist_mN}
\end{figure}

In \cref{fig:diff_dist_mN}, we present the normalized differential decay rate, $d\tilde\Gamma/dq^2\equiv(1/\Gamma)(d\Gamma/dq^2)$, for LNC $\nu$LEFT operators, switching on one operator at a time. The top (bottom) row shows the representative $P\to P'(V) \ell^+ N$ process $D^0\to\pi^-(\rho^-)\ell^+N$. The left, middle and right columns correspond to the scalar ($\calO^S_{dcN\ell1,2}$), vector ($\calO^V_{dcN\ell1,2}$), and tensor ($\calO^T_{dcN\ell}$) operators, respectively. Each panel shows the distributions for $m_N=0,\,0.50,\, \text{and}~0.75$~GeV, where solid and dashed curves correspond to the $\ell=e$ and $\ell=\mu$ flavors, respectively. The central values of the form factors and the meson masses are used as inputs. 
The distributions in magenta curves with $m_N=0$ coincide with the case of an SM-like left-handed massless neutrino, $X=\nu_x$. Since the neutrino flavor is not observed, they hold for both the LFC ($x=\ell$) and the LFV ($x\neq\ell$) operators. The results apply equally to the LNV case, with the final-state neutrino replaced by its antiparticle and the operators replaced by their tilde partners in \cref{tab:ops_LNV}. Note that the distributions of the corresponding SM processes coincide with the magenta curves for the vector-current operators shown in the middle panels.

The three different Lorentz structures lead to clearly distinct $q^2$ distributions. For processes $D^0\to\pi^-\ell^+N$ with $m_N=0$ (magenta curves), the distribution for the scalar operators is suppressed at low $q^2$, grows with $q^2$, and peaks close to the endpoint. For vector operators, in contrast, the distribution concentrates mainly in the low-$q^2$ region and decreases monotonically towards the endpoint. The distribution related to the tensor operator exhibits a bell-shaped behavior and peaks at intermediate $q^2$. For processes $D^0\to\rho^-\ell^+N$, the distribution for the scalar operators also shows a bell-shaped feature that vanishes at both ends and peaks at intermediate $q^2$, while the vector and tensor operators give broad distributions that remain sizable at low $q^2$ and decrease steeply towards the endpoint. The $q^2$ distribution therefore provides a useful diagnostic of the Lorentz structure of the underlying interaction. In contrast, the two scalar (or vector) operators related by a chirality flip of the quark current lead to identical $q^2$ distributions when switched on individually. They therefore cannot be distinguished using this observable alone.

A nonzero $m_N$ shifts the lower kinematic starting point to $(m_\ell+m_N)^2$, while the endpoint is unchanged.  As $m_N$ increases, the maximum of the distributions moves towards larger $q^2$. Since the distribution is normalized, it also becomes narrower and taller. The effect is stronger for the process $D^0\to\rho^-\ell^+N$, because its kinematic range is considerably narrower than that of $D^0\to\pi^-\ell^+N$, so a given $m_N$ removes a larger fraction of the available phase space and distorts the entire spectrum. For the process $D^0\to\pi^-\ell^+N$, by contrast, the curves for different $m_N$ approach each other at high $q^2$. A massive $N$ also enhances the effect of the charged-lepton mass. For $m_N=0$, the electron and muon distributions differ only when $q^2$ is very close to the lower endpoint, whereas for $m_N\neq0$, the $q^2$ threshold in the muon channel is noticeably higher and the $e$ and $\mu$ curves are clearly separated. The same qualitative behavior holds for the other $P\to P'/V$ modes, with the endpoint set by the corresponding mass difference $m_P-m_{P'/V}$.

\begin{figure}[t]
\centering
\includegraphics[width=0.49\textwidth]{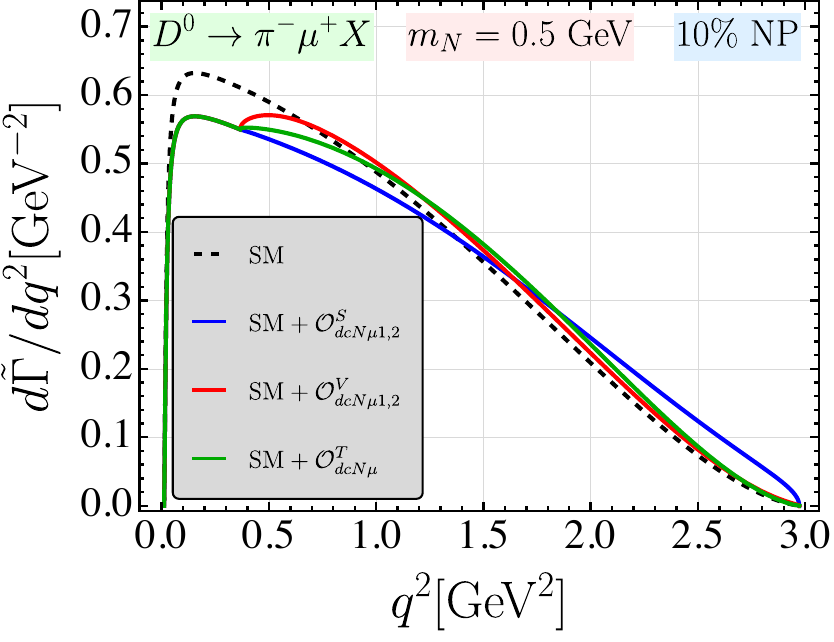}~~
\includegraphics[width=0.49\textwidth]{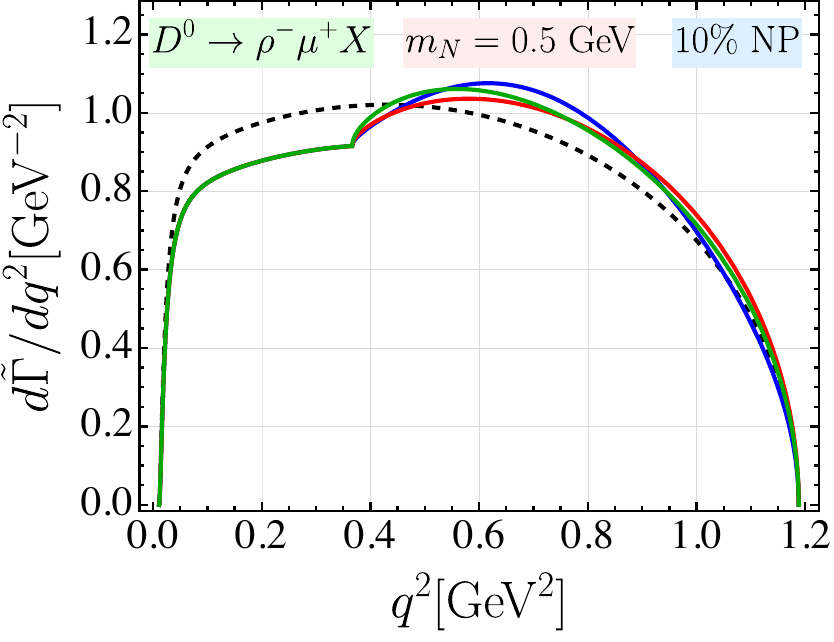} 
\caption{Normalized $q^2$ distributions for the processes $D^0\to\pi^-\mu^+X$ (left) and $D^0\to\rho^-\mu^+X$ (right) including both SM and NP contributions. The black dashed curve shows the SM distribution. The colored curves also include a 10\% NP contribution in the total width from the scalar (blue), vector (red), or tensor (green) operator.
}
\label{fig:diff_dist_ops}
\end{figure}

Since $N$ escapes detection, the processes $P\to P'/V\ell^+N$ and the corresponding SM modes $P\to P'/V\ell^+\nu_\ell$ share the same visible final states, and the measured spectrum is their sum. Since the total observable rate is their sum, we can define an NP fraction, $\epsilon_{\rm NP}=\Gamma_{\rm NP}/\Gamma_{\rm tot}$ with $\Gamma_{\rm tot}=\Gamma_{\rm SM}+\Gamma_{\rm NP}$. The normalized distribution including both contributions then reads
\begin{equation}
\frac{1}{\Gamma_{\rm tot}}\frac{d\Gamma_{\rm tot}}{dq^2}
=(1-\epsilon_{\rm NP})\frac{d\tilde\Gamma_{\rm SM}}{dq^2}+\epsilon_{\rm NP}\frac{d\tilde\Gamma_{\rm NP}}{dq^2}, 
\label{eq:q2mix}
\end{equation}
where
$d\tilde\Gamma_i/dq^2=\Gamma_i^{-1} (d\Gamma_i/dq^2)$
with $i=$ SM or NP. 
In \cref{fig:diff_dist_ops}, we show the resulting distributions for the $\mu$-specific processes $D^0\to\pi^-\mu^+X$ and $D^0\to\rho^-\mu^+X$, respectively, with $m_N=0.5$~GeV and $\epsilon_{\rm NP}=10\%$, switching on one NP operator at a time. The black curve denotes the SM distributions, whereas the colored ones represent distributions including the additional NP contributions. The most striking feature is the kinematic threshold at $q^2=(m_\mu+m_N)^2$. Below this, the NP contribution vanishes, so for each operator the distribution is simply the SM one scaled by $(1-\epsilon_{\rm NP})$, i.e., depleted by $10\%$. At the threshold, the NP contribution is switched on, and the spectrum shows a kink, followed by an excess over the SM at larger $q^2$. Since the depletion below the threshold and the position of the kink are fixed by kinematics alone, this feature does not depend on the Lorentz structure of the NP interactions and provides a direct handle on $m_N$. Above the threshold, on the other hand, the distributions for different quark-current operators tend to split and can be used to distinguish among them. For lighter $N$, the threshold moves into the steep low-$q^2$ region, and the kink fades. For heavier $N$, the NP contribution is squeezed toward the endpoint, which sharpens the distortion until the available phase space is significantly reduced when $m_N$ approaches $m_D-m_{P'/V} -m_\ell$. Since these $10\%$ NP effects are comparable to current form-factor uncertainties, the threshold kink is expected to serve as the most robust signature for future high-statistics measurements at BESIII and Super Tau-Charm Facility (STCF)~\cite{Achasov:2023gey}.

\section{Numerical results}
\label{sec:results}

\begin{table}[t]
\renewcommand{\arraystretch}{0.9}
\begin{center}
\begin{tabular}{|c|c |c |c|}
\hline
Transition& Mode & SM prediction & Experimental measurement\\
\hline
\multirow{9}{*}{$c\to d e^+\nu_e$}
&$D^0\to \pi^-e^+\nu_e$ & $(2.64\pm0.31)\times 10^{-3}$ & $(2.91\pm 0.04)\times 10^{-3}$ \cite{BESIII:2015tql}\\
&$D^0\to \rho^-e^+\nu_e$ & $(1.75\pm0.24)\times 10^{-3}$ & $(1.46\pm0.08)\times 10^{-3}$ \cite{BESIII:2024lxg}\\
&$D^+\to \pi^0e^+\nu_e$ & $(3.41\pm0.41)\times 10^{-3}$ &$ (3.72\pm0.17)\times 10^{-3}$ \cite{BESIII:2017ylw}\\
&$D^+\to \rho^0 e^+\nu_e$ & $(2.25\pm0.31)\times 10^{-3}$ &$(1.87 \pm 0.06)\times 10^{-3}$ \cite{BESIII:2024lnh} \\
&$D^+\to \omega e^+\nu_e$ & $(1.91\pm0.26)\times 10^{-3}$ &$(1.69\pm0.11)\times 10^{-3}$ \cite{BESIII:2015kin} \\
&$D^+\to \eta e^+\nu_e$ & $(0.78\pm0.17)\times 10^{-3}$ &$(1.11\pm0.07)\times 10^{-3}$ \cite{BESIII:2025hjc}\\
&$D^+\to \eta^\prime e^+\nu_e$ & $(1.12\pm0.24)\times 10^{-4}$ &$(2.00\pm0.40)\times 10^{-4}$ \cite{BESIII:2018eom} \\
&$D_s^+\to K^0 e^+\nu_e$ & $(3.92\pm0.78)\times 10^{-3}$ &$(2.88\pm0.26)\times 10^{-3}$ \cite{BESIII:2024zft} \\
&$D_s^+\to K^{*0} e^+\nu_e$ & $(2.32\pm0.35)\times 10^{-3}$ &$(2.14\pm0.21)\times 10^{-3}$ \cite{BESIII:2026ceu} \\
\hline
\multirow{9}{*}{$c\to d \mu^+\nu_\mu$}
&$D^0\to \pi^-\mu^+\nu_\mu$ & $(2.61\pm0.31)\times 10^{-3}$ & $(2.67\pm 0.12)\times 10^{-3}$ \cite{BESIII:2018nzb}\\
&$D^0\to \rho^-\mu^+\nu_\mu$ & $(1.67\pm0.23)\times 10^{-3}$ & $(1.35 \pm 0.13) \times 10^{-3}$ \cite{BESIII:2021pvy} \\
&$D^+\to \pi^0\mu^+\nu_\mu$ & $(3.36\pm0.40)\times 10^{-3}$ &$ (3.50\pm0.15)\times 10^{-3}$ \cite{BESIII:2018nzb}\\
&$D^+\to \rho^0 \mu^+\nu_\mu$ & $(2.14\pm0.30)\times 10^{-3}$ &$(1.64\pm0.16)\times 10^{-3}$ \cite{BESIII:2024lnh}\\
&$D^+\to \omega  \mu^+\nu_\mu$ & $(1.82\pm0.25)\times 10^{-3}$ &$(1.77 \pm 0.21) \times 10^{-3}$ \cite{Ablikim:2020tmg} \\
&$D^+\to \eta\mu^+\nu_\mu$ & $(0.76\pm0.15)\times 10^{-3}$ &$(1.04 \pm 0.11) \times 10^{-3}$ \cite{Ablikim:2020hsc} \\
&$D^+\to \eta^\prime\mu^+\nu_\mu$ & $(1.05\pm0.20)\times 10^{-4}$ &$(1.92 \pm 0.28)\times10^{-4}$ \cite{BESIII:2024njj} \\
&$D_s^+\to K^0\mu^+\nu_\mu$ & $(3.84\pm0.72)\times 10^{-3}$ &$(2.89 \pm 0.29) \times10^{-3}$  \cite{BESIII:2025gov}  \\
&$D_s^+\to K^{*0}\mu^+\nu_\mu$ & $(2.22\pm0.33)\times 10^{-3}$ &($2.07 \pm 0.24) \times 10^{-3}$ \cite{BESIII:2026ceu} \\
\hline
\end{tabular}
\caption{SM predictions and experimental measurements on branching fractions of semileptonic $D,D_s$ decays. SM predictions have been evaluated using the LQCD \cite{Lubicz:2017syv, Lubicz:2018rfs} and LCSR \cite{Wu:2006rd} parameterizations. The listed references correspond to the most recent experimental results from the BESIII collaborations.}
\label{tab:sm-th}
\end{center}
\end{table}

\subsection{SM predictions and experimental results}

Since $D, D_s$ cannot semileptonically decay into a $\tau$ lepton due to its large mass,
we focus on the electron and muon final state modes. For the $D \to \pi$ transitions, we employ form factors computed using LQCD. For the remaining transitions without LQCD evaluations, we rely on LCSR results. In \cref{tab:sm-th}, we evaluated the SM predictions of all nine transitions for both electron and muon flavors, with the theoretical uncertainties arising from the form factors. These uncertainties are estimated using linear error propagation. The uncertainty on a branching ratio is obtained as
\begin{align}
\delta\mathcal{B} = \tau_P
\Big[\sum_i \Big(\delta f_i \int_{m_\ell^2}^{(m_P-m_{P'/V})^2} dq^2\,
\frac{\partial}{\partial f_i}\frac{d\Gamma}{dq^2}\Big|_{f=\bar f}\Big)^2
\Big]^{1/2},
\label{eq:BRuncertainty}
\end{align}
where $f_i$ is a form-factor parameter, namely, $f_i\in \{f(0), c_+, c_0, P_V, P_S\}$ for the processes $D\to\pi \ell^+ \nu_{\ell}$, $f_i\in\{f_+(0), a_{f_+}, b_{f_+}, f_0(0), a_{f_0}, b_{f_0}\}$ for the other processes $P\to P' \ell^+ \nu_{\ell}$, and $f_i\in\{V_0(0), a_0, b_0, A_1(0),\allowbreak a_1, b_1, A_2(0), a_2, b_2, \tilde{A}_3(0), a_3, b_3\}$ for the processes $P\to V \ell^+ \nu_{\ell}$. Here $\delta f_i$ is the quoted $1\sigma$ uncertainty of the parameter $f_i$, the derivative is  evaluated at the central value $\bar f$, and $\tau_P$ is the lifetime of the decaying meson. The integration runs over the full kinematically allowed range, with the lower limit set by the mass of the charged lepton $\ell = e,\mu$. Isospin factors for final states with neutral mesons, such as $1/2$ for the processes $D^+\to\pi^0 \ell^+ \nu_{\ell}$, $D^+\to\rho^0 \ell^+ \nu_{\ell}$, and $D^+\to\omega \ell^+ \nu_{\ell}$, are applied to both the central values and the uncertainties.

The BESIII measurements of the branching ratios for the nine processes are presented in the last column of \cref{tab:sm-th}. For both electron and muon flavors, due to the high-precision form-factor determinations from LQCD, the theoretical uncertainties associated with the processes $D^0\to\pi^-\ell^+\nu_\ell$ and $D^+\to\pi^0\ell^+\nu_\ell$ are about $12\%$. On the other hand, owing to the relatively large uncertainties from the LCSR, theoretical uncertainties for the processes $D^0\to\rho^-\ell^+\nu_\ell$, $D^+\to(\rho^0,\omega)\ell^+\nu_\ell$, and $D_s^+\to K^{*0}\ell^+\nu_\ell$ lie in the range of $13$--$15\%$, while for the processes $D^+\to(\eta,\eta')\ell^+\nu_\ell$ and $D_s^+\to K^0\ell^+\nu_\ell$, they are in the range of $19$--$22\%$. For the processes $D^0\to\pi^-\ell^+\nu_\ell$ and $D^+\to(\pi^0,\eta,\eta')\ell^+\nu_\ell$, the experimental branching fractions are higher than the SM predictions, whereas for the other transitions in \cref{tab:sm-th}, the opposite trend is observed. Since significant theoretical uncertainties persist in each case, our aim is to probe the NP scenarios in the $dc$ quark sector and constrain the relevant EFT WCs, which we discuss in the subsequent sections.  

\subsection{Constraints within LEFT}

Using the experimental inputs listed in \cref{tab:sm-th}, we first derive constraints on the LEFT WCs for the SM-like massless neutrinos. We focus on the LNC scenario, since the LNV operators receive the same constraints as the LFV operators. Unless otherwise specified, all WCs are taken to be real. We perform a $\chi^2$ fit by defining the 
$\chi^2$ function in terms of the WCs as
\begin{align}
\chi^2(C_i)=\sum_{j=1}^{n}
\frac{\big(O^{\rm th}_j(C_i)-O^{\rm exp}_j\big)^2}{
(\sigma_j^{\rm th})^2+(\sigma_j^{\rm exp})^2},
\end{align}
where $O^{\rm th}_j(C_i)$ denotes the theoretical prediction for the $j$th observable as a function of the WC $C_i$, $O^{\rm exp}_j$ is the corresponding experimental result, and $\sigma^{\rm th}_j$ and $\sigma^{\rm exp}_j$ represent the associated theoretical and experimental uncertainties, respectively. 
We neglect the theoretical uncertainties related to the NP contributions and take the SM uncertainties in \cref{tab:sm-th} as inputs for $\sigma^{\rm th}_j$. Here, $n$ denotes the total number of experimental observables (branching ratios) included in the fit, with $n=9$ for both lepton flavors. Since the tensor form factors are not yet available in the LCSR parameterization for the transitions $D^+ \to \eta$, $D^+ \to \eta'$, and $D_s^+ \to K^0$, no constraints on $C_{dc\nu \ell}^{T,\ell}$ can be derived from these channels. 

We first examine the LFC case in which NP contributions adds coherently to the SM terms and study the constraints from individual decay channels, fitting one WC at a time to each process separately. For both lepton flavors, the decay $D\to\pi\ell^+\nu_\ell$ provides the strongest constraint on the vector WCs, with $C^{V,e}_{dc\nu e1,2}=4.90^{+5.49}_{-5.80} \times 10^{-2}$ from $D^0\to\pi^-e^+\nu_e$ and $C^{V,\mu}_{dc\nu \mu1,2}=2.01^{+6.04}_{-6.43} \times 10^{-2}$ from $D^+\to\pi^0\mu^+\nu_\mu$ at 68\% CL. For the scalar WCs, the tightest single-channel bounds are set by the $D_s^+\to K^0\ell^+\nu_\ell$ process for both flavors, with $C^{S,e}_{dc\nu e1,2} \in [-22.23, 22.37] \times 10^{-2}$ and $C^{S,\mu}_{dc\nu\mu1,2}=13.57^{+23.19}_{-23.19} \times 10^{-2}$. The tensor WC is most stringently constrained by the $D^+\to\rho^0\ell^+\nu_\ell$ process for both flavors, with $C^{T,e}_{dc\nu e} \in [-5.88,5.83] \times 10^{-2}$ and $C^{T,\mu}_{dc\nu\mu}=-4.19^{+5.99}_{-6.00} \times 10^{-2}$. 

\begin{table}[t]
\begin{center}
\begin{tabular}{|c|c|c|c|}
\hline
Case & WCs & \multicolumn{2}{c|}{Fitted Results $(\times 10^{-2})$} \\
\cline{3-4}
& & LFC ($x=\ell$) & LFV ($x \neq \ell$) \\
\hline
& $C^{V,x}_{dc\nu e1}$ & $-0.75^{+2.64}_{-2.72} $ & $|C|<20.05$ \\
& $C^{V,x}_{dc\nu e2}$ & $6.18^{+2.74}_{-2.74}$ & $|C|<20.05$ \\
$\ell=e$ & $C^{S,x}_{dc\nu e1}$ & $|20.04|^{+8.34}_{-17.68}$ & $|C|\in [2.30,28.30]$ \\ 
& $C^{S,x}_{dc\nu e2}$ & $|20.04|^{+8.34}_{-17.68}$ & $|C|\in [2.30,28.30]$ \\
& $C^{T,x}_{dc\nu e}$  & $-0.02\pm 3.69$ & $|C|<3.69$ \\
\hline
& $C^{V,x}_{dc\nu \mu1}$ & $-1.25^{+2.82}_{-2.90} $ & $|C|<19.20$ \\
& $C^{V,x}_{dc\nu \mu2}$ & $4.97^{+2.86}_{-2.88}$ & $|C|<19.20$ \\
$\ell=\mu$ & $C^{S,x}_{dc\nu \mu1}$ & $-6.37^{+37.53}_{-9.18}$ & $|C| < 23.40$ \\
& $C^{S,x}_{dc\nu \mu2}$ & $-10.22^{+11.33}_{-7.72}$ & $|C|<23.40$ \\
& $C^{T,x}_{dc\nu \mu}$ & $-3.74^{+4.21}_{-4.44}$ & $|C|<4.01$ \\
\hline
\end{tabular}
\caption{Global fit of the LEFT WCs for two different flavors in the context of both LFC and LFV scenarios.
}
\label{tab:WC_global_fit_LFC}
\end{center}
\end{table}

\begin{figure}[t]
\centering
\includegraphics[width=0.33\textwidth]{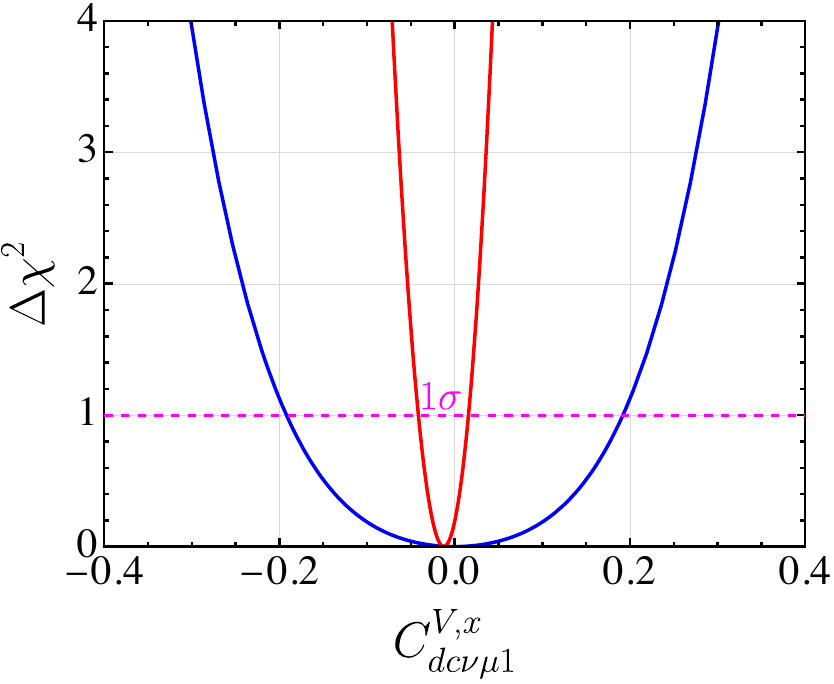}
\includegraphics[width=0.33\textwidth]{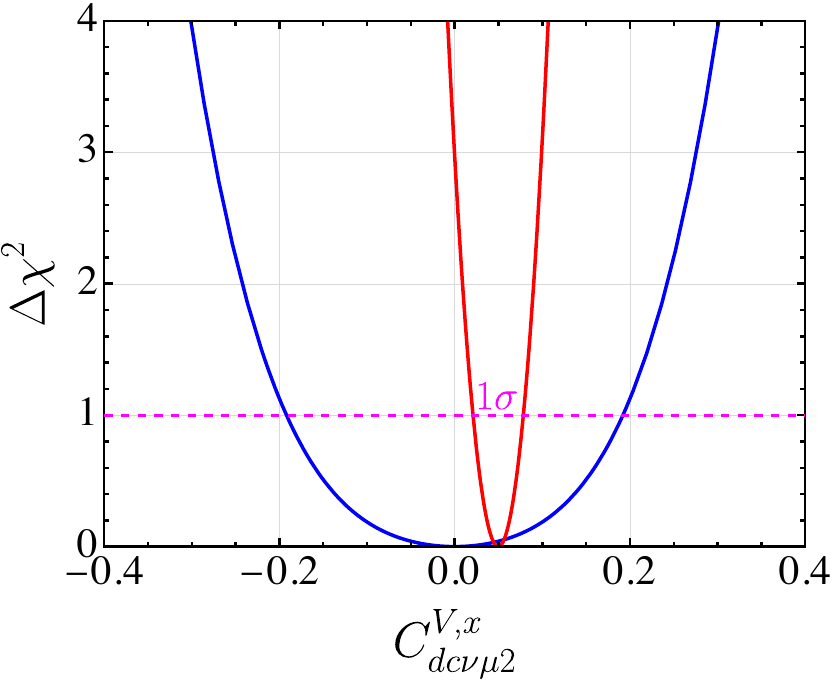}
\\
\includegraphics[width=0.33\textwidth]{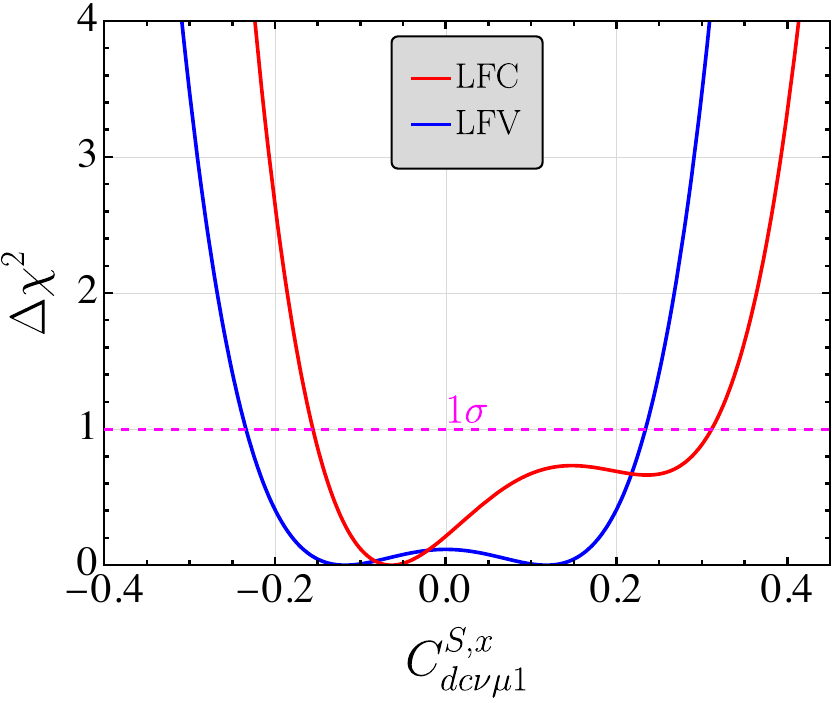} 
\includegraphics[width=0.33\textwidth]{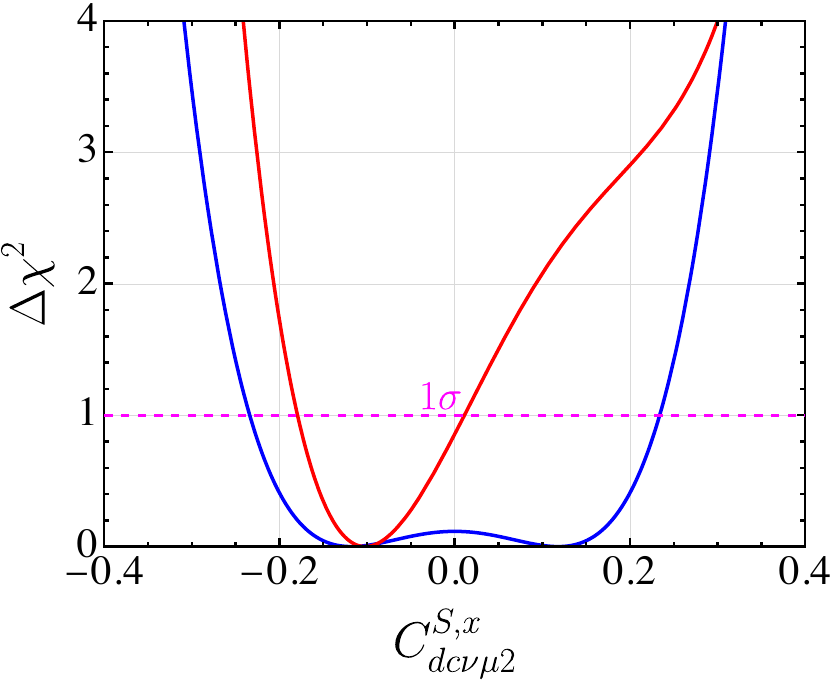}
\includegraphics[width=0.33\textwidth]{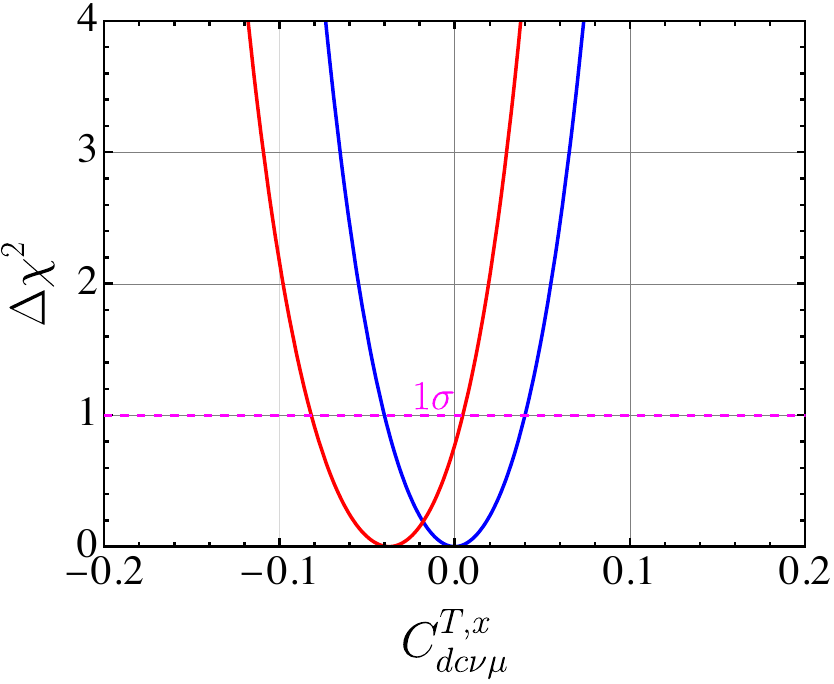}
\caption{Variation of $\Delta\chi^2$ function with all five LEFT WCs for muon flavor for both LFC and LFV scenarios.}
\label{fig:LEFT_1D}
\end{figure}

The results of the global fit to the WCs, incorporating all relevant processes governing the $c \to d$ transitions for each lepton flavor, are summarized in \cref{tab:WC_global_fit_LFC}, and the corresponding variation $\Delta\chi^2=\chi^2-\chi^2_{\text{min}}$ for muon flavor is shown in \cref{fig:LEFT_1D}, where $\chi^2_{\text{min}}=\chi^2(C_{\text{best-fit}})$. Among the extracted coefficients, $C_{dc\nu\ell1}^{V,\ell}$ yields the tightest constraint for both flavors, whereas the scalar WCs exhibit the loosest bounds: $C_{dc\nu e1}^{S,e}$ and $C_{dc\nu e2}^{S,e}$ are equally weakly constrained from the electron-flavor modes, while $C_{dc\nu\mu1}^{S,\mu}$ receives the loosest bound for the muon modes. The one-parameter fits show a clear hierarchy between the LFC and LFV scenarios. In the LFC case, EFT operators with the SM neutrino interfere with the SM amplitude. In the LFV case, the final-state neutrino flavor differs from the charged lepton flavor, so the NP contribution adds incoherently and the $\Delta \chi^2$ depends only on $|C_i|^2$. We therefore quote bounds on $|C_i|$ in the LFV case.

As seen in \cref{tab:WC_global_fit_LFC}, the vector couplings show the difference most clearly. 
The vector interference in the LFC case is not chirally suppressed, so the linear term dominates, and the fitting gives tight constraints on $C_{dc\nu\ell1}^{V,\ell}$, roughly an order of magnitude stronger than in the LFV case. 
For scalar operators, the interference with the SM is helicity suppressed in the LFC case. For the operator $\calO_{dc\nu \ell 1}^{S,\ell}$, the NP contribution to the branching ratio has the same-sign interference term in both processes $P \to P' \ell^+ \nu_{\ell}$ and $P \to V \ell^+ \nu_{\ell}$,
\begin{equation}
\Delta\mathcal{B}^{\rm NP}_{P\to P'}\propto (C_{dc\nu \ell1}^{S,\ell})^2+2 m_\ell \zeta_{P'} C_{dc\nu \ell1}^{S,\ell},\qquad
\Delta\mathcal{B}^{\rm NP}_{P\to V}\propto (C_{dc\nu \ell1}^{S,\ell})^2+2m_\ell \zeta_V\,C_{dc\nu \ell1}^{S,\ell},
\end{equation}
where $\zeta_{P'/V}>0$ incorporates the phase-space integration factors, whose exact values are not important for our discussion. The interference, therefore, only shifts the allowed region and produces a local minimum as shown in the bottom-left plot of \cref{fig:LEFT_1D}\footnote{For the electron flavor, we do not show the corresponding $\Delta\chi^2$ variations, as the interference effects are strongly suppressed by $m_e$.}. 
Therefore, the width of the $1\sigma$ constraint is essentially unchanged, and the LFC and LFV bounds are comparable. On the other hand, for the operator $\calO_{dc\nu \ell 2}^S$, the interference enters with opposite signs,
\begin{equation}
\Delta\mathcal{B}^{\rm NP}_{P\to P'}\propto (C_{dc\nu \ell2}^{S,\ell})^2+2 m_\ell \zeta_{P'} C_{dc\nu \ell2}^{S,\ell},\qquad
\Delta\mathcal{B}^{\rm NP}_{P\to V}\propto (C_{dc\nu \ell2}^{S,\ell})^2-2 m_\ell \zeta_V\,C_{dc\nu \ell2}^{S,\ell},
\end{equation}
so no common shift is possible. Here, the $m_{\mu}$-enhanced SM-NP interference tightens the constraint, and the LFC bound is stronger than the LFV one by approximately a factor of two. For the electron flavor, the interference term is suppressed by $m_e$ and negligible, so the LFC and LFV constraints on the scalar couplings coincide. 
For the tensor operator, the $\chi^2$ fit is dominated by the $P\to V$ modes, where the $m_\mu$-enhanced interference only shifts the allowed region without changing its width. As a result, the LFC and LFV constraints are of a similar size. For the electron flavor, they coincide since the interference terms are suppressed by $m_e$. Overall, the semileptonic $c\to d\ell^+\nu$ data constrain the vector operators most tightly in the LFC scenario. The electron flavor cannot distinguish between the LFC and LFV scenarios for scalar and tensor operators, whereas the muon flavor can partially distinguish them through the $m_\mu$-enhanced interference. Note that the above constraints and discussions regarding LFV operators apply equally to the LNV operators with a tilde, since their contributions to the branching ratios take the same form upon replacing $C_{dc\nu\ell1,2}^{S/V,x\neq\ell}\to \tilde C_{dc\nu\ell 1,2}^{S/V,x}$ and $C_{dc\nu\ell}^{T,x\neq\ell}\to \tilde C_{dc\nu\ell}^{T,x}$.

\begin{figure}[!t]
\includegraphics[width=\textwidth]{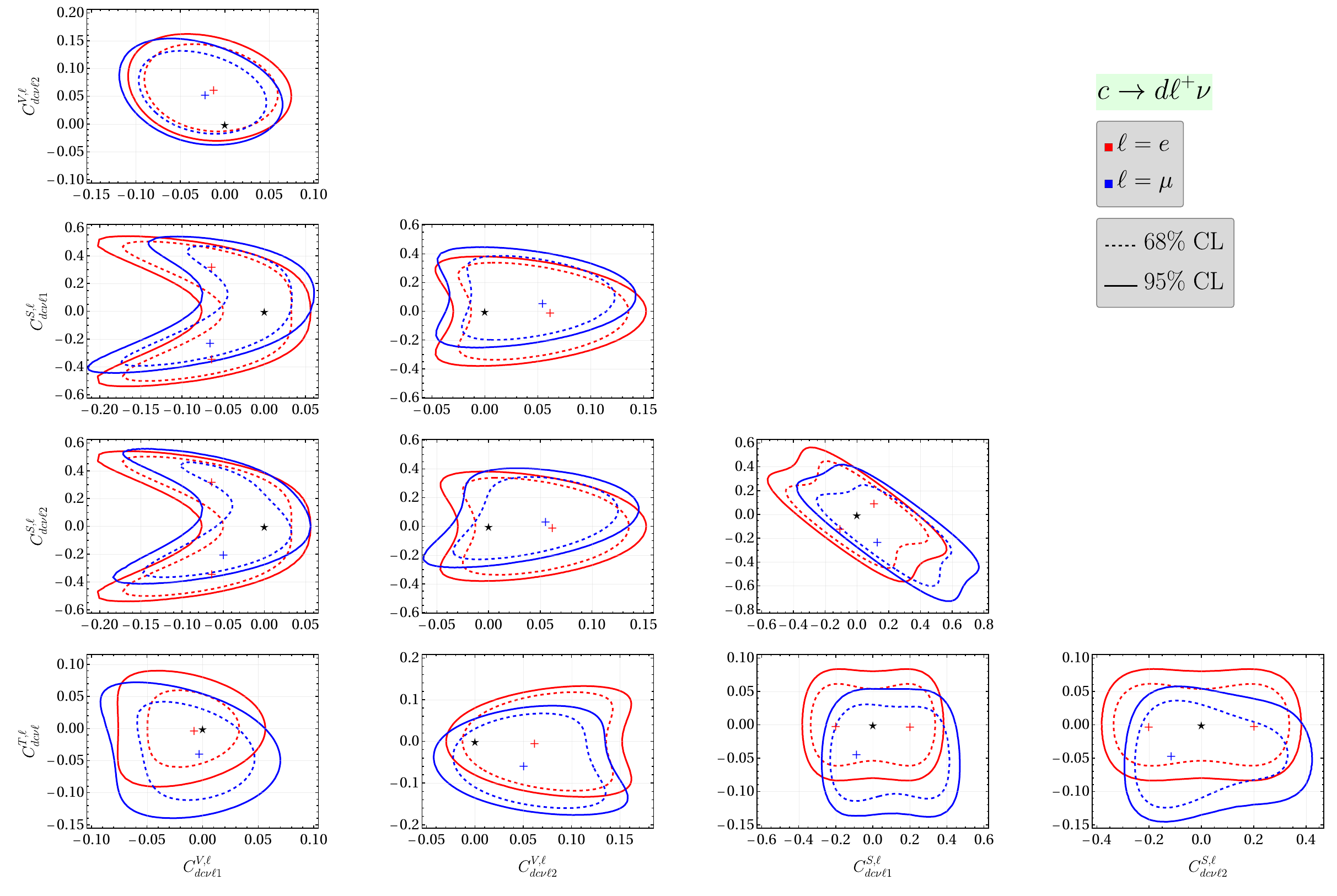} 
\caption{Two-dimensional $68\%$ (dashed) and $95\%$ (solid) CL allowed regions for the different LEFT WCs in the LFC case. The `$\star$' symbol represents the SM, while the red and blue `$+$' symbols denote the best fit values of the WCs for electron and muon flavors, respectively.}
\label{fig:LFC_2D}
\end{figure}

\Cref{fig:LFC_2D} shows the allowed regions in the planes of the WCs in the LFC case, obtained by switching on two WCs at a time (all others set to zero) and fitting the measured branching fractions for all processes collected in \cref{tab:sm-th}. The red (blue) contours correspond to $\ell=e$ ($\mu$), and dashed (solid) contours to the 68\% (95\%) CL regions. The elliptical-shaped correlations in the vector–vector and scalar–scalar operators follow from the parity properties of the hadronic matrix elements. For the vector operators, the left- and right-handed quark currents contain the vector and axial-vector currents with opposite relative signs. Since only the vector current contributes to $P \to P'$ transitions, the two operators interfere constructively, and the rates depend only on $(1+C^{V,\ell}_{dc\nu \ell1}+C^{V,\ell}_{dc\nu \ell2})^2$. In $P\to V$ transitions, which are dominated by the axial-vector current, the interference is instead destructive, and the rates are mainly sensitive to $(1+C^{V,\ell}_{dc\nu \ell1}-C^{V,\ell}_{dc\nu \ell2})^2$. The precise $P\to P'$ data\footnote{Among the $D\to P$ modes, the $D\to\pi$ channels provide the strongest constraints, owing to their precisely measured branching fractions and the LQCD form factors \cite{Lubicz:2018rfs}.} thus fix the sum of the two coefficients, while the less precise $P\to V$ data constrain their difference, resulting in the anti-correlated allowed region in the $C^{V,\ell}_{dc\nu \ell1}$–$C^{V,\ell}_{dc\nu \ell2}$ plane. An analogous pattern arises for the two scalar operators. $P\to P'$ decays proceed through the scalar current and depend on $C^{S,\ell}_{dc\nu \ell1}+C^{S,\ell}_{dc\nu \ell2}$, whereas $P\to V$ decays proceed through the pseudoscalar current and depend on $C^{S,\ell}_{dc\nu \ell1}-C^{S,\ell}_{dc\nu \ell2}$. The strong constraint from $P\to P'$ modes confines the scalar coefficients to a narrow band along $C^{S,\ell}_{dc\nu \ell1}\simeq-C^{S,\ell}_{dc\nu \ell2}$. This band is closed only by the weaker sensitivity of the $P\to V$ modes, so sizable values of the individual scalar coefficient remain allowed. The scalar–vector and tensor–vector interference terms are proportional to the $m_\ell$. For $\ell=e$, these terms are negligible, and the allowed regions are essentially symmetric under $C^{S/T,\ell}_{dc\nu \ell1,2}\to -C^{S/T,\ell}_{dc\nu \ell1,2}$. For $\ell=\mu$, they become sizable and render the contours asymmetric, as can be seen in the second, third, and fourth rows of \cref{fig:LFC_2D}. The best-fit values of the WCs, denoted by `$+$' symbols, are consistent with the SM expectation ($C_i = 0$ with `$\star$' symbols) within the current experimental precision. 

\begin{figure}[t]
\centering
\includegraphics[width=0.327\textwidth]{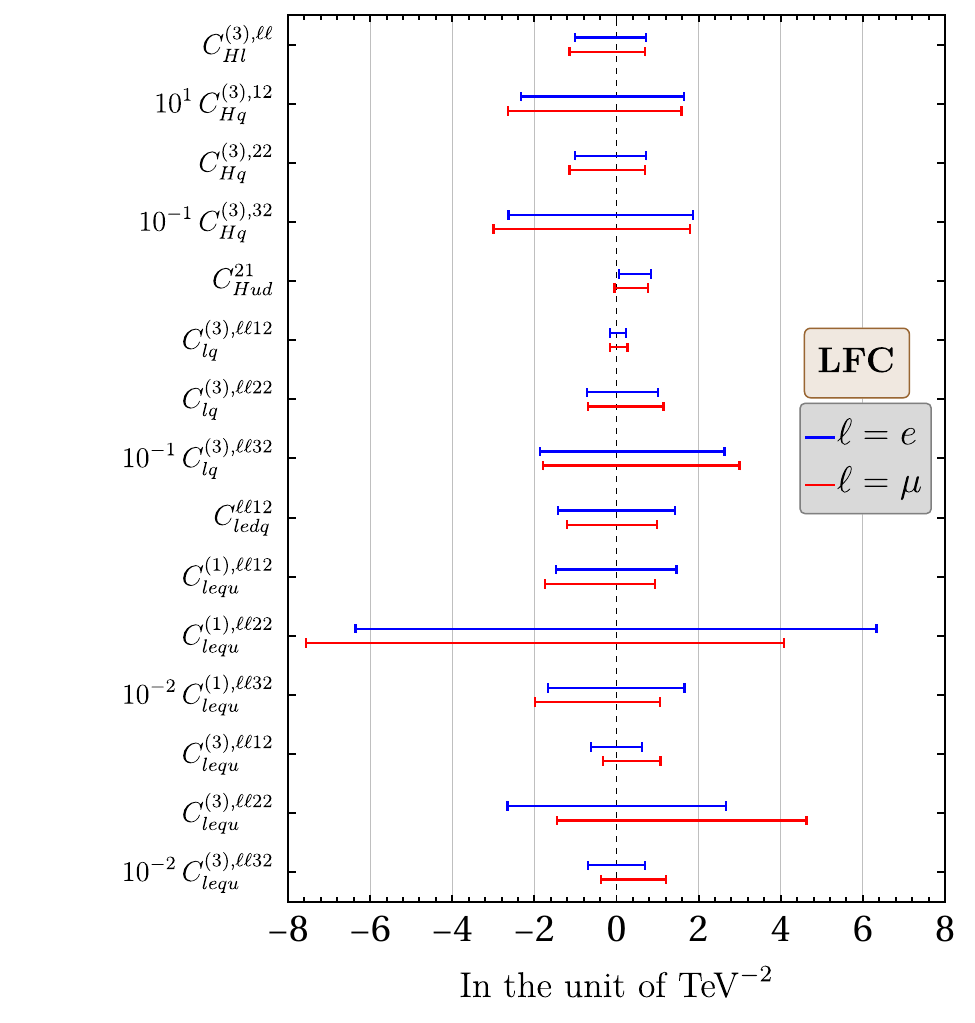}
\includegraphics[width=0.327\textwidth]{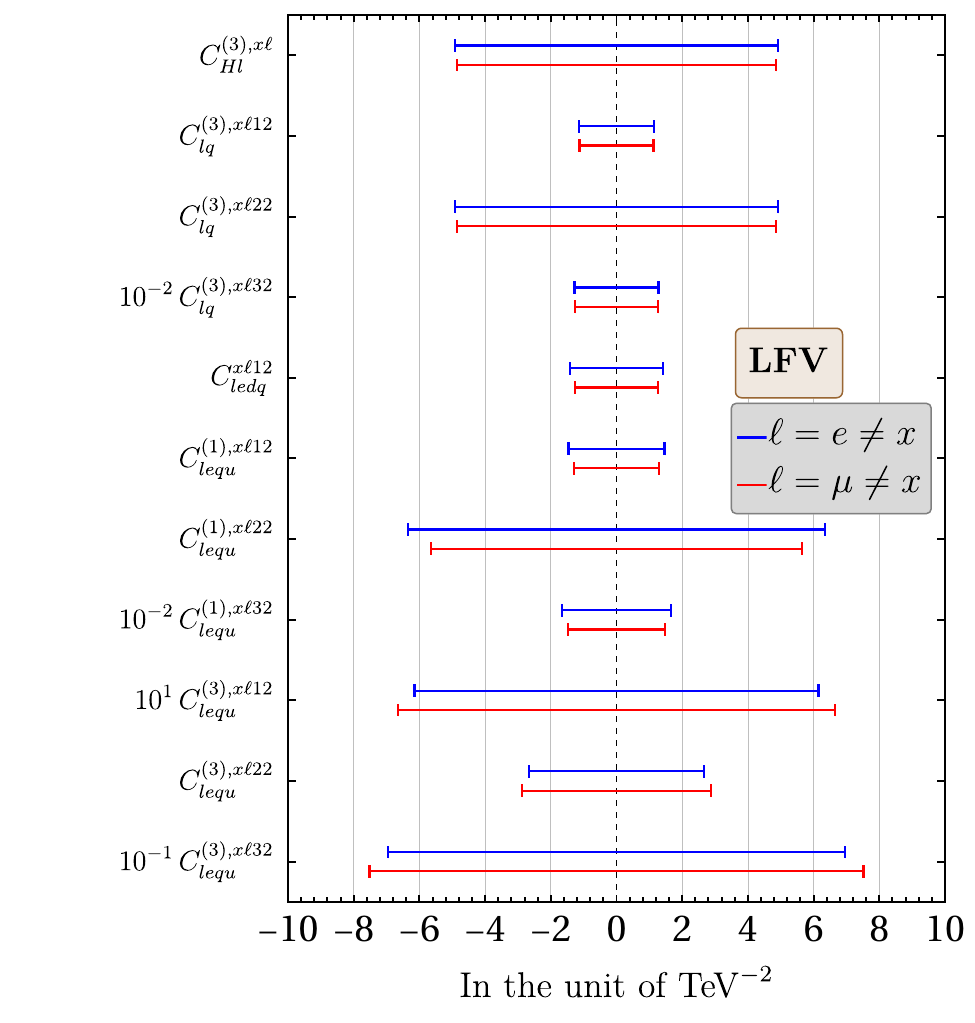}
\includegraphics[width=0.327\textwidth]{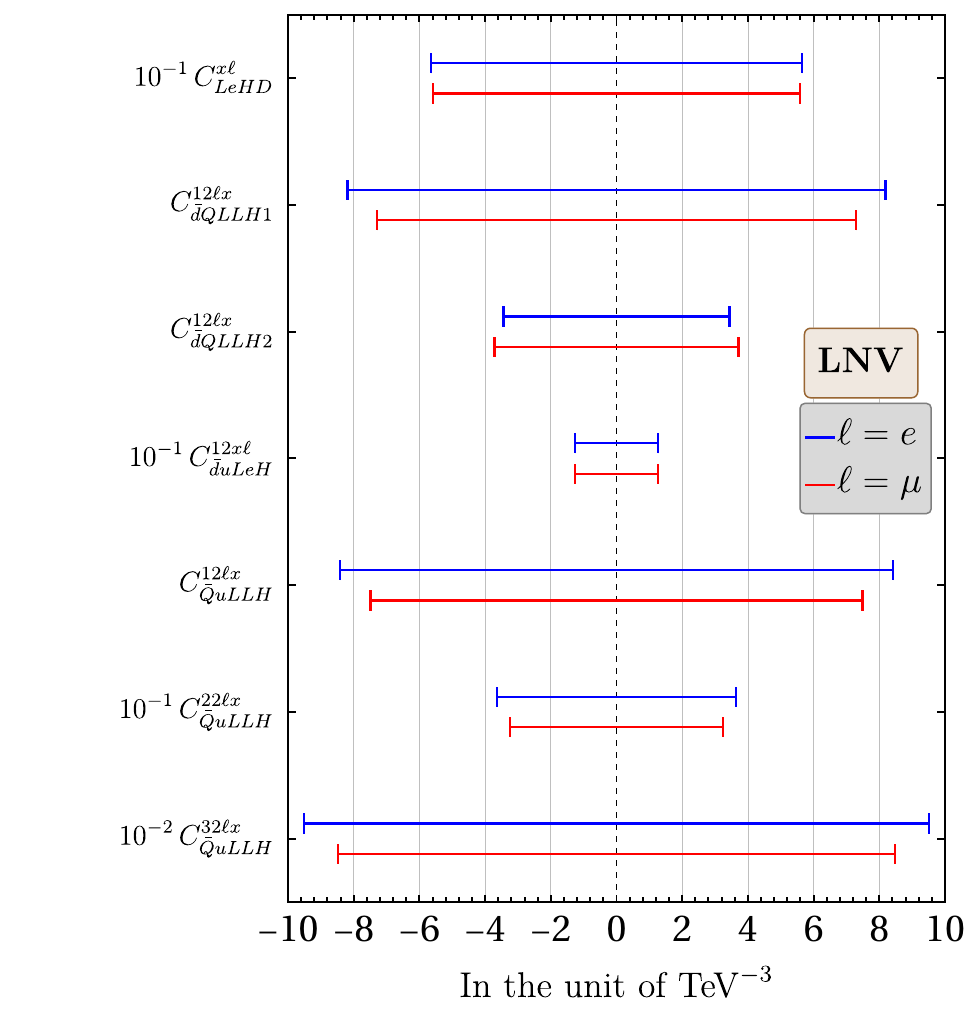}
\caption{Constraints on different SMEFT WCs relevant for the $c \to d \ell^+ \nu_x$ transition for two different charged-lepton flavors. The left, middle, and right panels correspond to the dim-6 LFC, dim-6 LFV, and dim-7 LNV operators, respectively. Note that in the LNV case,  the neutrino flavor (generation) index $x$ can be $e\,(1)$, $\mu\,(2)$, or $\tau\,(3)$. We also note that along the $y$-axis, some of the WCs are rescaled accordingly for better visualization.}
\label{fig:SMEFT_1D}
\end{figure}

Using the matching relations summarized in \cref{tab:wc.matching}, together with the RG evolution of the LEFT WCs, we obtain the one-at-a-time constraints on the SMEFT WCs at electroweak scale shown in \cref{fig:SMEFT_1D}. In the LFC case (left panel), the strongest bounds are on $C_{lq}^{(3),\ell\ell12}$ and $C_{Hq}^{(3),12}$, respectively. They contribute to $C^{V,\ell}_{dc\nu \ell 1}$, which has the same structure as the SM amplitude, so they interfere with it linearly. In the LFV and LNV cases (middle and right panels), there is no interference with the SM, so all bounds are symmetric and quadratic in origin. In both cases, the bounds on WCs involving quark doublet $Q$ weaken from first generation to third generation, following the CKM hierarchy. 
For the dim-6 operators, the least stringent constraint is on $C_{lequ}^{(1),x\ell 32}$, which is suppressed by $V_{td}$ and has no unsuppressed interference with the SM, and feeds the poorly determined $C^{S,x}_{dc\nu \ell 1}$. In the dim-7 LNV case, the constraints on the relevant WCs are relatively weaker than those of dim-6 operators, owing to their higher dimensionality.

\subsection{Constraints within $\nu$LEFT}

\begin{figure}[t]
\centering
\includegraphics[width=0.329\textwidth]{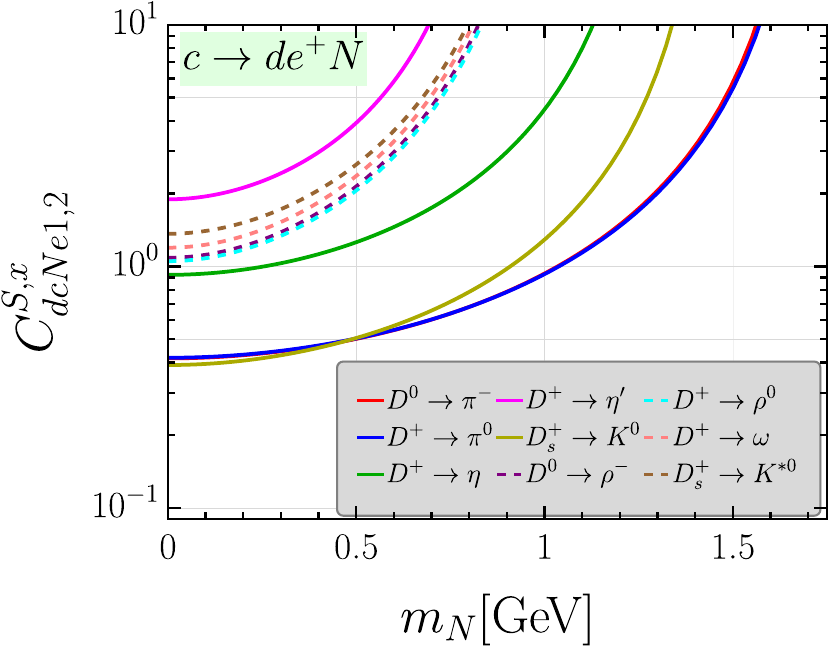}
\includegraphics[width=0.329\textwidth]{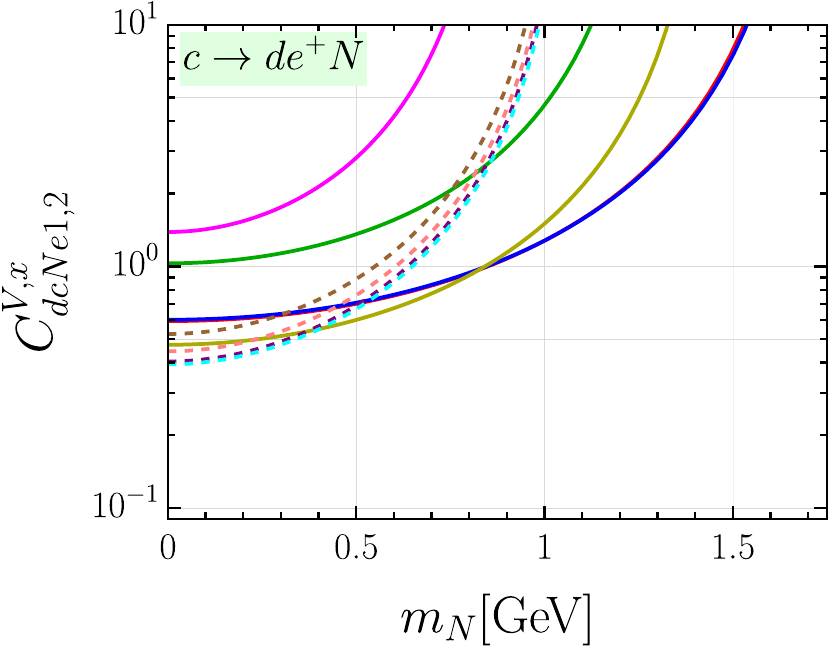} 
\includegraphics[width=0.329\textwidth]{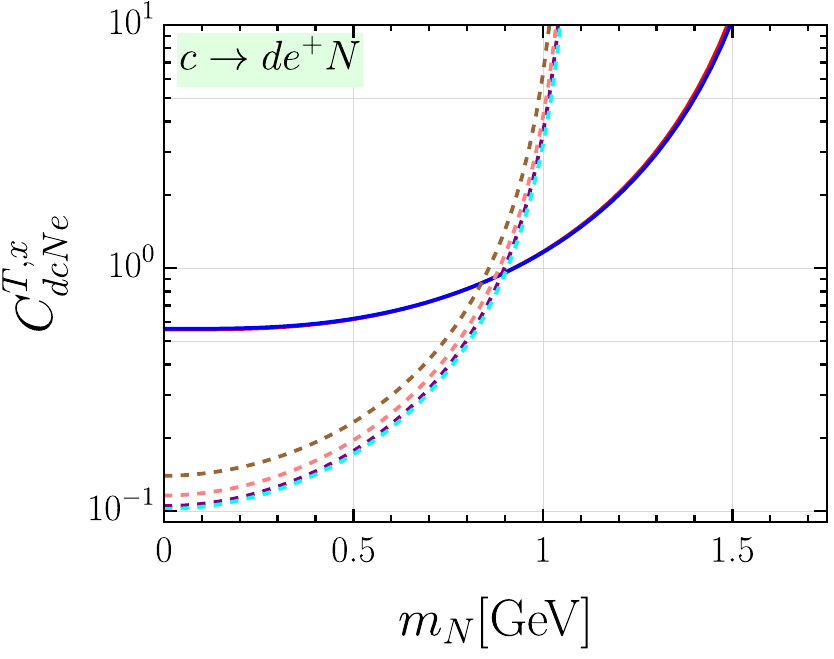}
\\
\includegraphics[width=0.329\textwidth]{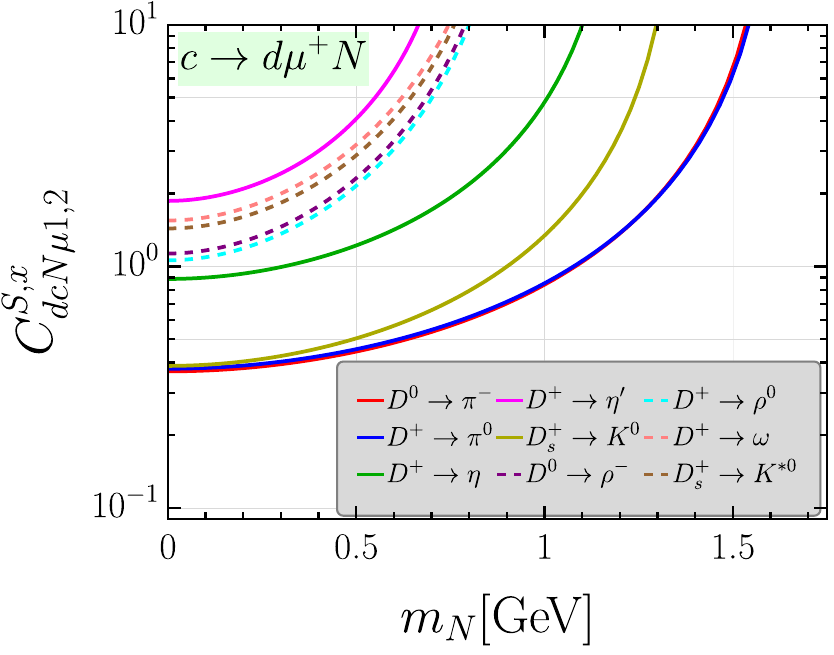}
\includegraphics[width=0.329\textwidth]{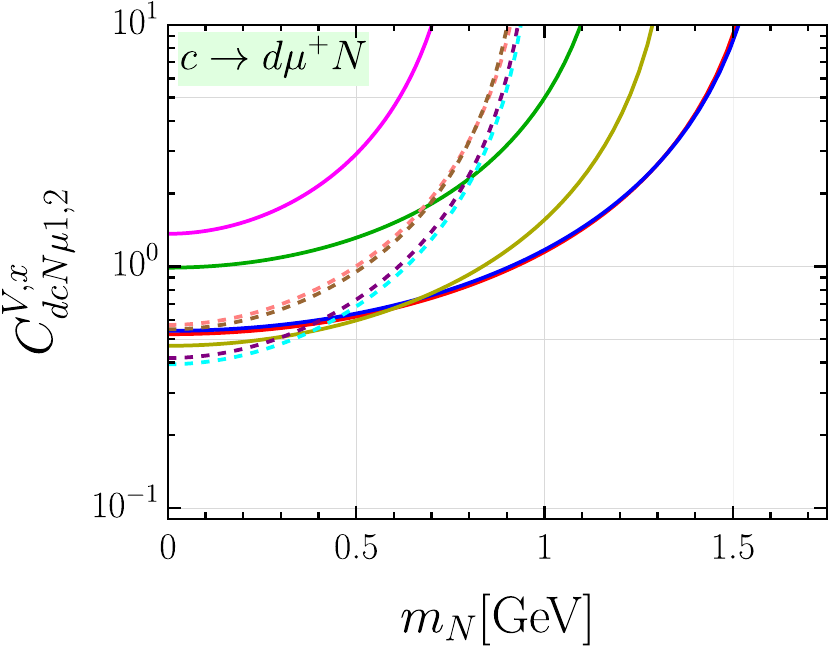} 
\includegraphics[width=0.329\textwidth]{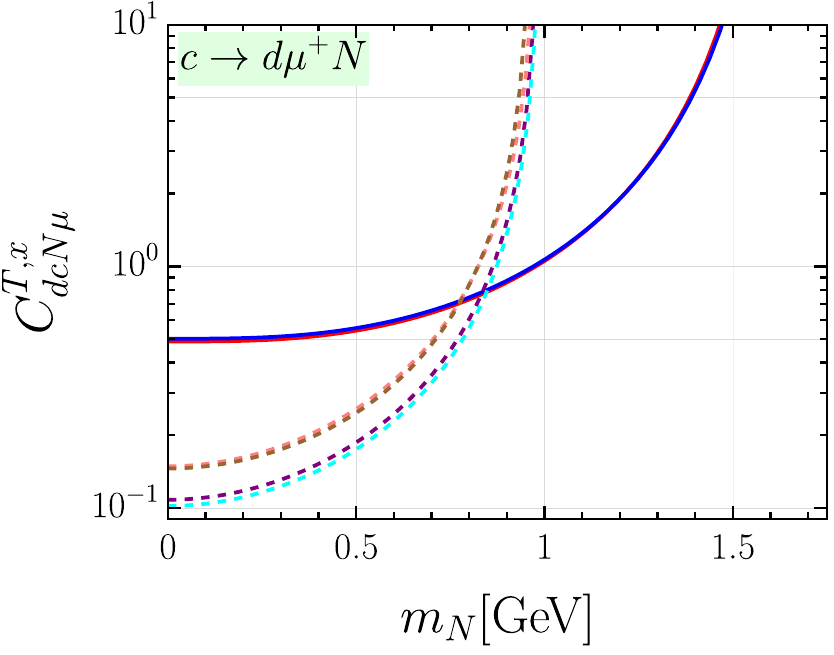}
\caption{Constraints on different $\nu$LEFT WCs as a function of $m_N$ for all possible processes tabulated in \cref{tab:sm-th}. The top and bottom panels correspond to the charged electron and muon flavors, respectively.}
\label{fig:nuLEFT_1D}
\end{figure}

\Cref{fig:nuLEFT_1D} shows the 95\% CL upper limits on the $\nu$LEFT WCs $C^{V,x}_{dcN\ell 1,2}$, $C^{S,x}_{dcN\ell 1,2}$, and $C^{T,x}_{dcN\ell}$ as functions of $m_N$, obtained from the nine processes in each charged lepton flavor. Owing to the chiral structure of the hadronic matrix elements, the two vector (scalar) operators give identical rates, so the limits apply equally to $C^{V,x}_{dcN\ell 1}$ and $C^{V,x}_{dcN\ell 2}$ ($C^{S,x}_{dcN\ell 1}$ and $C^{S,x}_{dcN\ell 2}$). For scalar WCs $C^{S,x}_{dcN\ell 1,2}$, the process $D_s^+\to K^0 e^+N$ yields the tightest constraint for $m_N\lesssim 0.47$~GeV in the electron channel, beyond which the processes $D\to\pi e^+N$ provide the strongest limit, while for the muon flavor, the processes $D\to\pi \mu^+N$ are the most constraining over the entire mass range. For vector WCs $C^{V,x}_{dcN\ell 1,2}$ with the electron flavor, the most stringent limits arise from the processes $D\to\rho e^+N$, up to $m_N\simeq 0.40$~GeV. Beyond this mass point, the constraints from the $D\to\rho e^+N$ processes weaken more rapidly than that from the process $D_s^+\to K^0 e^+N$, owing to the comparatively smaller phase space available, so that the process $D_s^+\to K^0 e^+N$ provides the strongest bound up to $m_N\simeq 0.83$~GeV. Beyond this mass point, the processes $D\to\pi e^+N$ take over and give the most stringent limits up to the kinematic endpoint. For the muon flavor, the process $D^+\to\rho^0\mu^+N$, closely followed by $D^0\to\rho^-\mu^+N$, gives the strongest limit up to $m_N\simeq 0.38$ GeV. Above this mass point, the process $D_s^+\to K^0 \mu^+N$ dominates up to $m_N\simeq 0.60$~GeV, after which the processes $D\to\pi \mu^+N$ provide the strongest constraints up to the kinematic endpoint. For tensor WC $C^{T,x}_{dcN\ell}$, the bounds are dominated by the processes $D\to\rho e^+(\mu^+)N$ up to $m_N\simeq 0.90~(0.85)$ GeV for the electron (muon) flavor, above which the processes $D\to\pi e^+(\mu^+)N$ give the most stringent constraints.

For the $P\to P'$ transitions, the differences between the electron and muon flavor limits are small and nearly independent of $m_N$ over most of the kinematically allowed range. The limits for muon-flavor processes $D\to\pi\mu^+ N$ are stronger by about $10\%$ for $m_N\lesssim 1$~GeV than those of electron modes, and marginally stronger for the process $D^+\to\eta \mu^+ N$ (by $\lesssim 4\%$ for $m_N\lesssim 0.8$~GeV). For $D_s^+\to K^0$ transition, the two limits agree within about $1\%$ for $m_N\lesssim 0.6$~GeV, while above this mass the limits for the electron flavor become slightly stronger, by about $1\text{--}4\%$ for $m_N\lesssim 1$~GeV. For $D^+\to\eta'$ transition, the two limits agree within about $4\%$ for $m_N\lesssim 0.5$~GeV. Close to the respective kinematic endpoints, the limits on muon-flavor operators weaken more rapidly owing to the reduced phase space. For the three $P\to V$ transitions, i.e., $D^0\to\rho^-$, $D^+\to\rho^0$ and $D_s^+\to K^{*0}$, the limits for both electron and muon flavors differ by about $0\text{--}6\%$ for $m_N\lesssim 0.3$~GeV, with the muon limits generally weaker, while for $D^+\to\omega$ transitions, the muon limit is weaker by about $30\%$ already at small $m_N$, reflecting the different measured branching ratios and uncertainties in the two lepton channels. The difference grows with $m_N$, reaching about $15\text{--}35\%$ for the $\rho$ and $K^{*0}$ modes and $50\text{--}65\%$ for $D^+\to\omega$ at $m_N\simeq 0.8$~GeV, owing to the smaller phase space available in the muon channel. In summary, the stringent limits on these dimensionless WCs lie approximately in the range $0.1\text{--}1$ when $m_N$ runs from 0 to 1 GeV.

\begin{figure}[t]
\includegraphics[width=\textwidth]{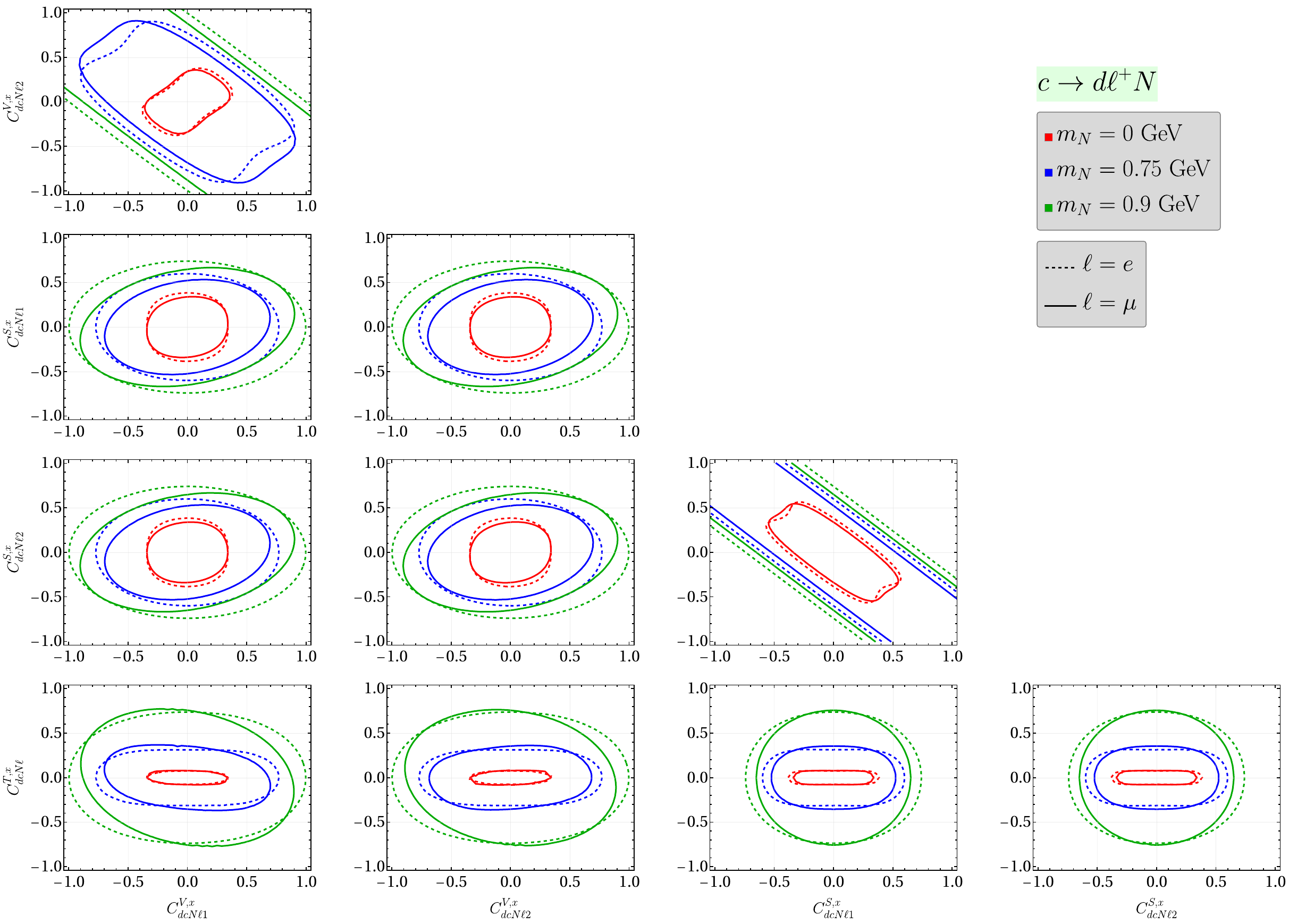} 
\caption{Two-dimensional allowed regions at 95\% CL in different $\nu$LEFT WC pairs for $c\to d\ell^+N$ transitions. Red, blue, and green contours correspond to $m_N = 0$, $0.75$ and $0.9$~GeV, respectively, while dashed (solid) contours denote the electron (muon) flavor.}
\label{fig:nuLEFT_2D}
\end{figure}

\Cref{fig:nuLEFT_2D} shows the two-dimensional 95\% CL allowed regions for pairs of the $\nu$LEFT WCs for three representative benchmark RHN masses $m_N=0$, $0.75$, and $0.90$~GeV (red, blue, and green contours), respectively. Since $N$ does not interfere with the SM neutrino, the NP rate adds incoherently to that of the SM and is  quadratic in the WCs. Consequently, in contrast to the LFC SM neutrino case in \cref{fig:LFC_2D}, all allowed regions are centered on the origin and are symmetric under simultaneous sign flip $(C_i,C_j)\to(-C_i,-C_j)$. Since $P\to P'$ decays are insensitive to the axial-vector (pseudoscalar) combination $C^{V(S),x}_{dcN\ell1}-C^{V(S),x}_{dcN\ell2}$, the direction $C^{V(S),x}_{dcN\ell1}=-C^{V(S),x}_{dcN\ell2}$ is constrained only by $P\to V$ decays. As $m_N$ increases, the phase space of the processes $P\to V e^+(\mu^+)N$, whose kinematic endpoints $m_P-m_V-m_e(m_\mu)\simeq 1.1~(1.0)$~GeV lie well below those of the dominant processes $D\to\pi e^+(\mu^+)N$ [$\simeq 1.7~(1.6)$~GeV], shrinks much faster, so that this direction becomes progressively unconstrained. On the other hand, since the charged lepton has opposite chirality in the vector and in the scalar or tensor operators, their interference requires a chirality flip of $\ell$, and the corresponding terms are proportional to $m_\ell$, as shown in \cref{eq:P2P_diff_rate,eq:P2V_diff_rate}. Because the interference terms for muon-flavor modes are enhanced by $m_\mu$, the resulting elliptical constraints are tilted relative to those for electron-flavor operators. In contrast, $N$ is a right-handed field in all LNC operators, its mass enters the interference terms only through the kinematic factor $q^2-m_\ell^2+m_N^2$ (up to the global triangle-function factor). This $m_N$-dependent effect can be seen, for instance, in the $C^{V,x}_{dcN\ell1,2}$--$C^{T,x}_{dcN\ell}$ plane for muon flavor. At $m_N=0.9$ GeV, close to the kinematic endpoints of the $P\to V$ transitions, their contribution is strongly phase-space suppressed and the correlation is driven by the $P\to P'$ transitions alone, so both $C^{V,x}_{dcN\ell1}$--$C^{T,x}_{dcN\ell}$ and $C^{V,x}_{dcN\ell2}$--$C^{T,x}_{dcN\ell}$ planes display the same anticorrelation. The above results, in both single- and two-operator analyses, apply to the LNV case with the WCs replaced by their partners with a tilde.

\subsection{Constraints within $\nu$SMEFT}

\begin{figure}[t]
\centering
\includegraphics[width=0.45\textwidth]{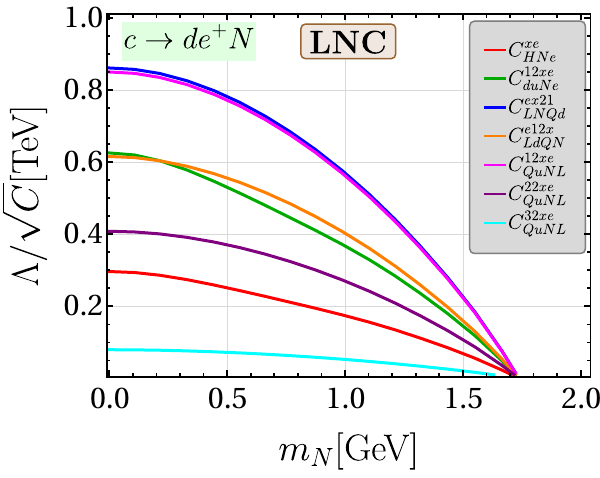}~~
\includegraphics[width=0.45\textwidth]{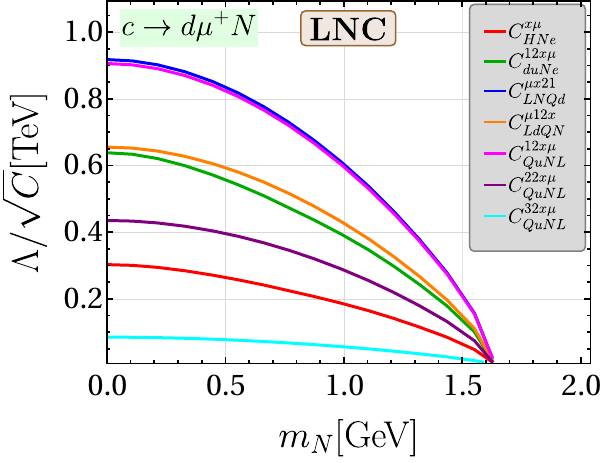} 
\caption{95\% CL limits in the $\Lambda/\sqrt{C}-m_N$ plane for the $c \to d\ell^+ N$ transition, from a global fit to $P \to (P', V)\,\ell^+ N$ processes in the LNC scenario. Only one $\nu$SMEFT operator is switched on at a time, and $x$ labels the RHN flavor.}
\label{fig:nuSMEFT_LNC_1D}
\end{figure}

\begin{figure}[t]
\centering
\includegraphics[width=0.45\textwidth]{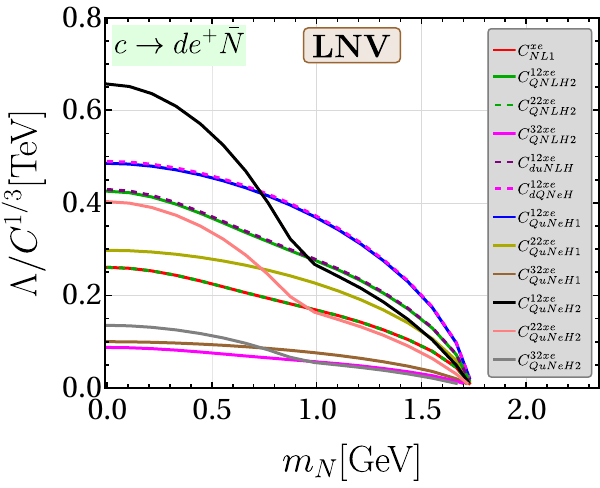}~~
\includegraphics[width=0.45\textwidth]{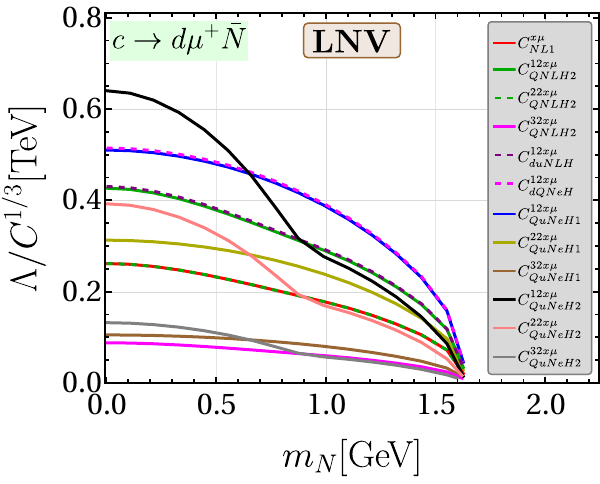} 
\caption{Same as \cref{fig:nuSMEFT_LNC_1D} but for the LNV scenario.}
\label{fig:nuSMEFT_LNV_1D}
\end{figure}

Following the matching relations given in \cref{tab:wc.matching} and considering the RG evolution of $\nu$LEFT WCs in \cref{eq:RG_ST}, we translate the constraints on the $\nu$LEFT WCs into constraints on the corresponding $\nu$SMEFT WCs. For the LNC scenario, after performing a global fit considering all nine modes, 95\% CL limits on the EFT scale ($\Lambda$) are presented in \cref{fig:nuSMEFT_LNC_1D} as a function of $m_N$ for both electron and muon flavors, respectively. The operators $\calO_{LNQd}^{\ell x 21}$ receive the strongest constraints in both flavors, yielding $\Lambda \simeq 0.82~(0.89)$ TeV in the limit $m_N\to 0$ and $\Lambda\simeq 0.61~(0.69)$ TeV for $m_N=0.86~(0.81)$ GeV\footnote{These are two representative values, where the non-zero value is chosen to be half of the kinematic end point, $m_N = (m_P - m_{P'/V} - m_\ell )/2$.}, for $\ell=e~(\mu)$, respectively. These limits are closely followed by the operator $\calO_{QuNL}^{12x\ell}$. For the LNV scenario, the results are displayed in \cref{fig:nuSMEFT_LNV_1D}. In this case, the operator $\mathcal{O}_{QuNeH2}^{12x\ell}$ receives the most stringent limit up to $m_N\lesssim 0.73~(0.64)$~GeV for $\ell=e~(\mu)$, respectively. Above those mass points, its rate falls more rapidly and the operators $\mathcal{O}_{dQNeH}^{12 \ell x}$ 
and $\mathcal{O}_{QuNeH1}^{12x\ell}$ become best constrained.
The knee in the constraints on the operators $\mathcal{O}_{QuNeH2}^{i2x\ell}$ arises from their matching onto the $\nu$LEFT tensor operators. As the top-right panel of \cref{fig:nuLEFT_1D} shows, the constraint on the tensor operator is dominated by the $P\to V$ modes below a certain $m_N$, and the $P\to P'$ modes give the stronger constraint above it. Consequently, in the global fit of the $\nu$SMEFT WCs, the $P\to V$ modes dominate the bounds on these operators for $m_N\lesssim 0.90~(0.85)$~GeV for the electron (muon) flavor, and the $P\to P'$ modes take over beyond that mass point. For the LNC scenario, the operator $\mathcal{O}_{LdQN}^{\ell 12x}$ also matches onto the $\nu$LEFT
tensor operator, but the knee does not appear in its constraint. This is because the operator $\mathcal{O}_{LdQN}^{\ell 12x}$ generates the scalar and tensor operators together, with $C^{T,x}_{dcN\ell}/C^{S,x}_{dcN\ell1}=1/4$ at the matching scale. After the RG evolution, the scalar WC is enhanced ($\times1.79$) and the tensor one is reduced ($\times0.83$), so the ratio drops to $\simeq 0.12$. The contribution is therefore dominated by the scalar WC, so the bound falls smoothly with $m_N$ and the tensor-driven knee is washed out.

The sensitivity of the present analysis is limited by theoretical and experimental uncertainties, which are reflected in the uncertainties of the extracted LEFT WCs in \cref{tab:WC_global_fit_LFC}. On the theoretical side, the uncertainties in the hadronic form factors, particularly those obtained from LCSR, constitute an important source of uncertainty. Improved LCSR determinations, together with future LQCD calculations for additional channels, would help reduce these uncertainties and enhance the sensitivity to possible NP contributions. On the experimental side, several relevant decay channels still suffer from sizable uncertainties in their measured branching ratios. Improved experimental precision in these channels would provide stronger constraints on the WCs and, in combination with more precise theoretical inputs, could enable a more precise identification of potential deviations from the SM.

\section{Summary}
\label{sec:summary}

In this work, we have explored the semileptonic $c \to d\ell^+ X$ transitions as a probe of physics beyond the Standard Model, considering both the SM-like massless neutrino $X=\nu(\bar{\nu})$ and massive RHN $X=N(\bar{N})$. For different types of lepton number/flavor conserving or violating processes determined by the invisible particle $X$ in the final state, we have identified relevant four-fermion operators within the LEFT and $\nu$LEFT frameworks, and matched them to their counterparts in the SMEFT and $\nu$SMEFT frameworks with full SM gauge symmetry. We then derived the general expressions for the differential decay widths of $P\to P' \ell^+ X$ and $P\to V\ell^+ X$ in terms of $\nu$LEFT WCs. Based on the expressions, we have investigated the $q^2$ distributions for both $P \to P'$ and $P \to V$ transitions at several representative mass points in the RHN scenario, which are beneficial in discriminating among different Lorentz structures of effective operators. Especially, the lower endpoint of the $q^2$ distribution in $P\to P'/V$ transitions provides direct sensitivity to the RHN mass.

Using the available experimental data for all nine $P\to P'/V$ modes mediated by $c\to d$ transitions, and form factors available from LQCD and LCSR, we have performed individual and global $\chi^2$ analyses and derived constraints on the corresponding LEFT WCs. In the LFC scenario, the most stringent constraints on scalar ($C_{dc\nu \ell 1,2}^{S,\ell}$), vector ($C_{dc\nu \ell 1,2}^{V,\ell}$) and tensor ($C_{dc\nu \ell}^{T,\ell}$) WCs have been obtained from the $D_s^+ \to K^0$, $D \to \pi$, and $D^+ \to \rho^0$ transitions, respectively. After performing a global fit, we have found that, owing to the similar operator structure to the SM, the vector operator $\mathcal{O}_{dc\nu\ell1}^{V,\ell}$ is the most stringently constrained for both electron and muon flavors. In the LFV scenario, the tensor operator $\mathcal{O}_{dc\nu\ell}^{T,x\neq\ell}$ gets the strongest constraints. The charged-lepton mass plays a crucial role in determining these constraints, both for the individual WCs and through the interference between different WCs. Consequently, we have investigated the two-dimensional correlations among different LEFT WCs and assessed how the charged-lepton mass affects the interference between different WCs.  We have obtained analogous results for the LNV scenario with the SM-like neutrino. Finally, by using the matching results with the SMEFT along with RG evolution, we have translated the resulting constraints on the LEFT WCs into bounds on the corresponding SMEFT WCs.

After that, we have examined the same semileptonic transitions by considering a heavy RHN in the invisible final state. Using the available experimental inputs, we have derived constraints on the $\nu$LEFT WCs as a function of the RHN mass, studied the two-dimensional correlations, and examined the impact of the RHN mass ($m_N$). After performing a global fit, we have translated the constraints onto the $\nu$SMEFT operators by employing the matching relations, including RG evolution effects, and obtained bounds on the corresponding effective scales. In the LNC scenario, the operator $\calO^{\ell x21}_{LNQd}$ receives the most stringent constraint, corresponding to an effective scale of approximately $820~(890)$ GeV in the massless-RHN limit for the electron (muon) flavor. For the LNV scenario, the operator $\calO_{QuNeH2}^{12x\ell}$ is stringently constrained for $m_N \leq 0.73~(0.64)$ GeV for the electron (muon) flavor, and above that mass point, the operator $\calO_{dQNeH}^{12x\ell}$ has the stringent limit.

\section*{Acknowledgements}

This work was supported
by Grants No.\,NSFC-12305110, 
No.\,NSFC-12647103,
and No.\,NSFC-12035008.
\appendix

\section{Helicity amplitudes}
\label{sec:hel_amp}

The helicity amplitudes for the processes $P \to P' \ell^+ N$ relevant to the $c \to d$ transitions are
\begin{subequations}
\label{eq:HampP2P}
\begin{align}
\tilde{H}_{V,0}(q^2) &=\sqrt{\lambda(m_P^2,m_{P'}^2,q^2) \over q^2} f_+(q^2), 
\\
\tilde{H}_{V,t}(q^2) & ={m_P^2-m_{P'}^2 \over \sqrt{q^2}} f_0(q^2), 
\\
\tilde{H}_S(q^2) &  =  {m_P^2-m_{P'}^2 \over m_c-m_d} f_0(q^2), 
\\
\tilde{H}_T(q^2) &  = - {\sqrt{\lambda(m_P^2,m_{P'}^2,q^2)} \over m_P+m_{P'}} f_T(q^2).
\end{align}
\end{subequations}
The helicity amplitudes for the processes $P \to V \ell^+ N$ relevant to the $c \to d$ transitions are
\begin{subequations}
\label{eq:HampP2V}
\begin{align}
H_{V,\pm}(q^2) & = (m_P+m_V) A_1(q^2) \pm \frac{\sqrt{\lambda(m_P^2,m_V^2,q^2)}} {m_P+m_V} V_0(q^2), 
\\
 H_{V,0}(q^2) & =- \frac{m_P+m_V}{2m_V \sqrt{q^2}}
 \left[ (m_P^2-m_V^2-q^2) A_1(q^2) - \frac{\lambda(m_P^2,m_V^2,q^2)} {(m_P+m_V)^2} A_2(q^2)\right], 
 \\
H_{V,t}(q^2) & = -\sqrt{ \frac{\lambda(m_P^2,m_V^2,q^2)}{q^2}} A_0(q^2), 
\\
H_S(q^2)  & = -\frac{\sqrt{\lambda(m_P^2,m_V^2,q^2)}}{m_c+m_d} A_0(q^2),
\\
H_{T,\pm}(q^2) &  =\frac{1}{\sqrt{q^2}} \left[ \pm (m_P^2-m_V^2) T_2(q^2) + \sqrt{\lambda(m_P^2,m_V^2,q^2)} T_1(q^2) \right], 
\\
H_{T,0}(q^2)  & = \frac{1}{2m_V} \left[ - (m_P^2+3m_V^2-q^2) T_2(q^2) + \frac{\lambda(m_P^2,m_V^2,q^2)}{m_P^2-m_V^2} T_3(q^2) \right]. 
\end{align} 
\end{subequations}

\bibliography{refs}
\bibliographystyle{utphys28mod}

\end{document}